\documentclass[aps,pre,twocolumn,superscriptaddress,nofootinbib]{revtex4-2}

\usepackage[percent]{overpic}
\usepackage{amsmath}
\usepackage{array}[=2016-10-06]
\usepackage{graphicx}
\usepackage{amssymb}
\usepackage{color}
\usepackage{mathrsfs}
\usepackage{verbatim} 
\usepackage[colorlinks,linkcolor=blue,urlcolor=cyan,citecolor=blue,anchorcolor=blue]{hyperref}
\usepackage[T1]{fontenc}
\usepackage{orcidlink}
\usepackage{tikz}
\usetikzlibrary{arrows.meta}
\usepackage[T1]{fontenc}

\definecolor{blue}{rgb}{0.0,0.0,0.0}

\begin{document}	
\title{Laplace motion in harmonic confinement: Inequivalence between internal and external force
fields}
\author{Qing Wei\orcidlink{0000-0001-5287-9430}}
\affiliation{Max Planck Institute for the Physics of Complex Systems, N{\"o}thnitzer Stra{\ss}e
38, 01187 Dresden, Germany}
\author{Wei Wang\orcidlink{0000-0002-1786-3932}}
\email{weiwangnuaa@gmail.com}
\affiliation{Institute of Physics \& Astronomy, University of Potsdam, 14476 Potsdam, Germany}
\author{Yingjie Liang\orcidlink{0000-0002-3201-6969}}
\affiliation{College of Mechanics and Engineering Science, Hohai University,
211100 Nanjing, China}
\author{Ralf Metzler\orcidlink{0000-0002-6013-7020}}
\email{rmetzler@uni-potsdam.de}
\affiliation{Institute of Physics \& Astronomy, University of Potsdam, 14476 Potsdam, Germany}

\begin{abstract}
We study Laplace motion (LM) under the influence of harmonic confinement. LM provides a simple
subordination-based model for Brownian yet non-Gaussian diffusion, in which Brownian motion is
subordinated to a gamma process. Two distinct implementations of the harmonic potential are
compared. In the internal construction, the confining force acts on the Brownian parent process
in operational time before subordination. In the external construction, the force acts directly
in physical time on the LM-driven process. For both constructions, the displacement probability
density function (PDF), mean squared displacement (MSD), \textcolor{blue}{mean-squared increment,
time-averaged MSD and kurtosis are derived.} We show that the two constructions are generally
inequivalent. The internal construction leads to a Gaussian stationary displacement PDF, whereas
the external construction preserves the non-Gaussian features of the LM and yields a stationary
PDF with exponential tails. The mean squared displacement and kurtosis also exhibit different
relaxation behaviours. \textcolor{blue}{ The stationary kurtosis distinguishes the two
constructions even when their stationary MSD coincide.} These findings demonstrate that the order
in which confinement and subordination are introduced plays a crucial role in confined
subordinated dynamics. We further discuss the inequivalence between the Fokker-Planck equations
of the two constructions, as well as the physical regimes in which each construction is expected
to be appropriate.
\end{abstract}

\maketitle

\section{Introduction}

Diffusion in complex systems often deviates from classical Brownian
behaviour.  In many systems, the probability density function (PDF)
of particle displacements is distinctly non-Gaussian and frequently
exhibits Laplace-like or exponential tails~\cite{kotz2001}, even
though the mean squared displacement (MSD) grows linearly with time
\cite{wang2012,miotto2021,rusciano2022,alex2023,roichman2020,nampoothiri2022njp}.
This intriguing coexistence of normal diffusive scaling and non-Gaussian
displacement statistics is commonly referred to as Brownian yet non-Gaussian
(BYNG) diffusion. It has attracted considerable attention because it
demonstrates that the MSD alone is generally insufficient to characterise
the underlying stochastic dynamics, and that the full displacement PDF
and higher-order statistics are required to discriminate between distinct
microscopic mechanisms giving rise to apparently identical diffusive
scaling. \textcolor{blue}{For accelerating subdiffusion described by a
bi-fractional diffusion equation, the multidimensional propagator and its
asymptotic behaviours were derived analytically in~\cite{awad2022}. The
crossover between the two subdiffusive regimes was further characterised
in terms of the MSD, skewness, and kurtosis.} Pronounced non-Gaussian
displacement statistics are also ubiquitous in glassy and supercooled
systems, where they are commonly associated with dynamical heterogeneity
\cite{Chaudhuri2007,Sposini2023Glass}.  The widespread occurrence of such
exponential tails across microscopically distinct systems naturally raises
the question of whether they originate from a common statistical mechanism.

A widely used framework for describing such behaviour is the diffusing
diffusivity (DD) model, in which the diffusion coefficient of a
tracer particle is itself treated as a time dependent random process
\cite{slater}. Specific realisations include fluctuating diffusivities
constructed as the square of an Ornstein-Uhlenbeck (OU) process
\cite{chechkin2017,sposini2018,sposini2020}, Cox-Ingersoll-Ross or
Feller-type process \cite{yann2018,yann2019,yann2022}, two-state switching
process \cite{grebenkov2019,akimoto2016,Sakamoto2023}, and other variants
\cite{jain2017,tyagi2017,jain2016}. Analytically, such models are commonly
treated using two main approaches: subordination \cite{fogedby1994}
and path-integral techniques \cite{graham1977}. The influence of random
diffusivity on viscoelastic transport has also been investigated in
Refs.~\cite{wang2020,wang2026,krapf2024,krapf2020,balcerek2023}, where
unexpected crossover behaviours can emerge. More recently, the role
of diffusivity heterogeneity in BYNG search processes has attracted
increasing attention, with studies showing that heterogeneity may
have contrasting effects: it can reduce the efficiency of a single
searcher while enhancing extreme search events governed by the
fastest among multiple searchers~\cite{Sposini2024PRE,Sposini2024}.
Several alternative mechanisms have been proposed to account for
Laplace or approximately exponential displacement PDFs,
including superstatistical models \cite{sposini2018,GrossmannBeta2024},
quenched random environments \cite{LuoYi2018,LuoYi2019,PachecoPozo2021},
fluctuations in polymer or molecular size and the associated diffusivity
\cite{baldovin2019,nampoothiri2021,nampoothiri2022njp,HidalgoSoria2020},
and fluctuations in the number of steps completed by a random walker
within a finite observation time \cite{BarkaiBurov2020}. Beyond transient
exponential non-Gaussianity, stretched Gaussian displacement PDFs
have also been reported in strongly heterogeneous media, and in some systems
exponential non-Gaussian statistics persist even over long measurement
times~\cite{LuoYi2019,Bustos2022,CherstvyBeta2018,GrossmannBeta2024,Singh2023}.
A recent review~\cite{akimoto2026} provides a comprehensive overview of the
experimental evidence for deviations from Gaussian behaviour, together with
a systematic discussion of the corresponding theoretical frameworks.

Closely related to the DD framework, another useful model for BYNG is the
Laplace motion (LM) \cite{kotz2001}. In the mathematical and financial
literature, this process is also known as the variance-gamma process
\cite{madan1990,madan1998}. In its simplest form, LM in laboratory time $t$
can be represented as Brownian motion evaluated at a random operational time,
\begin{eqnarray}\label{LM0} L(t)=B[\tau(t)].  \end{eqnarray} Here $B(\tau)$
denotes Brownian motion in the operational time $\tau$, while $\tau(t)$ is a
gamma process, also known as a L{\'e}vy-gamma process \cite{applebaum2009}.
This construction gives rise to non-Gaussian displacement statistics while
preserving the linear growth of the MSD. More generally, LM belongs to the
broader class of subordinated stochastic processes \cite{baule2005, eule2009,
magdziarz2007fractional,magdziarz2008equivalence,barkai2001fractional,sokolov2002solutions,chechkin2021relation,Hughes1995,feller1971,Bochner1962},
in which a parent process evolving in operational time is observed through
a random physical time clock. Such models provide a natural framework for
describing non-Gaussian behaviour and temporal heterogeneity in complex
systems. Recently, a fractional variant of LM, i.e., the parent process is
fractional Brownian motion \cite{mandel1968}, has also been investigated both
theoretically \cite{gajd17,kozu06} and in applications \cite{meer04,gant09}.

As many physical realisations of diffusion take place in restricted
environments, confined stochastic processes form an important class of
models in nonequilibrium statistical physics. A paradigmatic example is
the OU process, which describes Brownian motion in a harmonic potential
and serves as a minimal model for relaxation toward a stationary state
\cite{uhlenbeckOrnstein1930,Risken1984}. Confinement is commonly modelled
either through reflecting boundaries or harmonic potentials. Representative
examples include Brownian particles confined in optical traps,
where the trapping potential is often well approximated by a harmonic
potential~\cite{neuman2004,volpe2013,jeon2013,norregaard2017manipulation,scott2023extracting},
single particle tracking in cellular membranes and
microdomains, where compartmentalisation gives rise to confined
diffusion that can be modelled by reflecting boundaries or
corrals~\cite{kusumi1993,ritchie2005,mortensen2021,daumas2003},  or
diffusion of nanoparticles in polymer solutions and networks, where
the polymer mesh acts as an effective cage~\cite{masaro1999,xue2016}.
For anomalous diffusion, however, confinement is not a straightforward
extension of the Brownian case, but rather provides a sensitive probe of
relaxation dynamics~\cite{jeon2012}, ergodicity breaking~\cite{liang2023},
first passage properties~\cite{wiese2019}, and the structure of stationary
density functions~\cite{guggenberger2019,vojta2020}.

\begin{figure}
\centering
\includegraphics[width=0.9\linewidth]{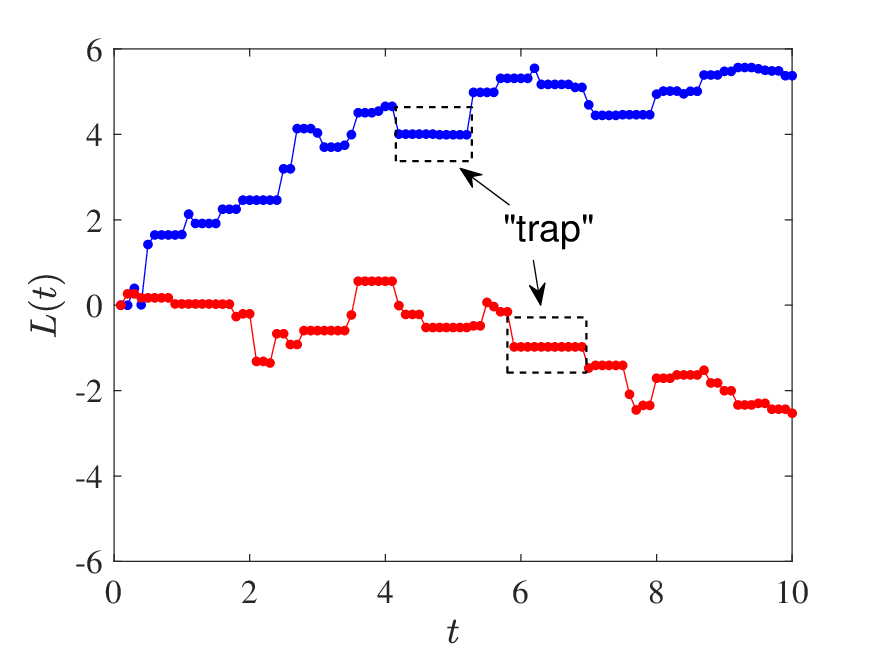}
\caption{Two representative trajectories of LM $L(t)$. The dashed rectangles highlight
plateau-like segments. \textcolor{blue}{The label "trap" denotes this apparent immobilisation
of the process in the absence of a physical trapping potential.} For details, see Fig.~3 of
Ref.~\cite{wang2025}.}
\label{figure0}
\end{figure}

An important question is how confinement affects the dynamics of LM. Since
LM trajectories exhibit intermittent plateau-like segments due to the
random operational time clock, as illustrated in Fig.~\ref{figure0}, their
response to confinement is intuitively not expected to be a straightforward
extension of Brownian confinement.  In fact, there are two distinct ways to
incorporate the action of a force field~\cite{baule2015,deng2019}. In the first
construction, the force acts on the parent process in operational time before
subordination. It therefore affects the parent dynamics during the periods
of operational time evolution, while leaving the random clock responsible
for the plateau-like segments unchanged. In the second construction, the
force acts directly on the time-changed process in physical time. It can
thus influence the entire physical time trajectory, including both the
mobile periods and the plateau-like segments. These two constructions are
here referred to as internal and external force fields, respectively.

This distinction between internal and external action has previously been
discussed for LM with a constant drift $v$ \cite{wang2025}. It was shown
that the PDF develops a central Gaussian region that expands with time,
while outside this region the PDF retains a non-Gaussian form. As
the contribution of the far-out non-Gaussian tails becomes progressively
negligible, the kurtosis converges to the Gaussian value of $3$ at long
times. In the presence of an external drift, the PDF remains symmetric and
centred around $x=v t$, whereas for an internal drift this symmetry is broken
and the difference appears mainly in the accumulation of probability in the
PDF tails. Thus, for a constant drift, the inequivalence between
the two constructions is present but relatively mild. However, a constant
drift does not lead to a stationary state. It therefore remains unclear how
this inequivalence of the possible constructions manifests itself under
harmonic confinement, where a stationary state may emerge. In this work,
we demonstrate that harmonic confinement strongly amplifies the difference
between the two constructions, leading to markedly distinct dynamics in the
resulting statistical quantities, including PDF, MSD and kurtosis.

The treatment in this study is developed in a one-dimensional setting. The
remainder of this paper is organised as follows. Section~\ref{section2} briefly
reviews LM and its subordination representation. In Secs.~\ref{section3}
and \ref{section4}, we study LM under internal and external harmonic
potential respectively, and derive the corresponding PDF, MSD, and
kurtosis. \textcolor{blue}{To facilitate the comparison with single-particle
tracking experiments \cite{scott2023extracting,wang2026ergodic,manzo2015},
we also derive analytical expressions for the mean time-averaged MSD (TAMSD)
for both constructions and validate our results through numerical simulations.}
In Sec.~\ref{section5}, we discuss the origin of the inequivalence between
the two constructions and summarise the main conclusions.

\section{Laplace Motion}\label{section2}

The LM defined in Eq.~\eqref{LM0} results from the subordination of Brownian motion to a gamma process, which can equivalently be represented by the coupled Langevin equations \begin{subequations}
\label{eqs-LM} 
\begin{eqnarray} \frac{dB(\tau)}{d\tau} &=& \xi(\tau), 
\label{eq-LE} \\ 
\frac{d\tau(t)}{dt} &=& \varepsilon(t), \label{eq-gamma} 
\end{eqnarray} 
\end{subequations} 
following the subordination notation introduced in Refs.~\cite{fogedby1994,eule2012}. Here the parent process $B(\tau)$ is Brownian motion in the operational time $\tau$. The white Gaussian noise $\xi(\tau)$ has zero  first moment and autocovariance $
\left\langle \xi(\tau)\xi(\tau') \right\rangle = 2D_1\delta(\tau-\tau'), 
$
where \textcolor{blue}{$\langle\cdot\rangle$ denotes an ensemble average and} $D_1$ is the diffusion coefficient of the parent Brownian motion with physical dimension $\mathrm{length}^2/\mathrm{time}$. Without loss of generality, we consider the LM starting from an initial position $L(0)=B(0)=x_0$.

The PDF of the parent process in Eq.~\eqref{eq-LE} is Gaussian,
\begin{eqnarray}
\label{pdf-LE}
G(x,\tau|x_0)=\frac{1}{\sqrt{4 \pi D_1 \tau}} \exp \left(-\frac{(x-x_0)^2}{4 D_1 \tau}\right).    
\end{eqnarray} The subordinator $\tau(t)$ mapping 
the laboratory time $t$ onto the  operational time $\tau$, is the L{\'e}vy-gamma process that is the process with independent stationary increments \cite{sato1999,applebaum2009}. In Eq.~(\ref{eq-gamma}) $\varepsilon(t)$ denotes the formal derivative of the subordinator, commonly referred to as gamma noise. The PDF of the subordinator is thus given by \cite{kozu06}
\begin{eqnarray}\label{pdf-gamma}
h(\tau, t)=\frac{\eta^{\gamma t}}{\Gamma(\gamma t)} \tau^{\gamma t-1} e^{-\eta \tau},    
\end{eqnarray}
with shape parameter
$\gamma t$ and rate parameter $\eta$. $\gamma$ and $\eta$ have the
physical dimension ${\rm time}^{-1}$. \textcolor{blue}{Here $\Gamma(z)$ denotes the gamma function, defined as
$\Gamma(z)=\int_0^\infty u^{z-1}e^{-u}\,du$ for
$\operatorname{Re}(z)>0$~\cite{olver2010}.}
The Laplace transform of $h(\tau,t)$ with respect to $\tau$ is
\begin{eqnarray}\label{pdf-gamma-LT}
\widetilde h(s,t)
=
\int_0^\infty e^{-s\tau}h(\tau,t)d\tau
=
\left(
1+\frac{s}{\eta}
\right)^{-\gamma t}.
%=
%\exp[-t\Phi(s)]
\end{eqnarray}
%where the Laplace exponent of the gamma subordinator is\begin{eqnarray}\label{app-gamma-exponent}
%\Phi(s)
%=
%\gamma\ln\left(
%1+\frac{s}{\eta}
%\right).
%\end{eqnarray}

The PDF of the subordinated (or composite) process LM~\eqref{eqs-LM} is then given in terms of the subordination integral \cite{feller1971,sokolov2002solutions,gorenflo2012,chechkin2021relation}
\begin{eqnarray}\label{pdf-LM-x0-general}
P(x, t|x_0)=\int_0^{\infty} G(x,\tau|x_0) h(\tau, t) d \tau.
\end{eqnarray}
\textcolor{blue}{
Substituting Eqs.~\eqref{pdf-LE} and \eqref{pdf-gamma} into Eq.~\eqref{pdf-LM-x0-general}, we obtain
\begin{eqnarray}
\nonumber
P(x,t|x_0)
&=&
\frac{\eta^{\gamma t}}
{\Gamma(\gamma t)\sqrt{4\pi D_1}}
\int_0^\infty
\tau^{\gamma t-\frac32}
\\
&&\times
\exp\left[
-\eta\tau-\frac{(x-x_0)^2}{4D_1\tau}
\right]d\tau.
\end{eqnarray}
Using (10.32.10) in
Ref.~\cite{olver2010}
\begin{eqnarray}
\label{bessel-integral-representation}
\nonumber
K_\mu(z)
=
\frac12\left(\frac{z}{2}\right)^\mu
\int_0^\infty
y^{-\mu-1}
\exp\left(-y-\frac{z^2}{4y}\right)dy,~z>0,\\
\end{eqnarray}
and the symmetry relation 
$K_{-\mu}(z)=K_\mu(z)$, with 
$y=\eta\tau$,
$z=\sqrt{\eta/D_1}\,|x-x_0|$, and $\mu=1/2-\gamma t$,} we find
\begin{eqnarray}\label{pdf-LM-x0}
\nonumber
P(x,t|x_0)
&=&
\frac{\sqrt{\eta}}{\sqrt{\pi D_1}\Gamma(\gamma t)}
\left(
\frac{|x-x_0|}{2}\sqrt{\frac{\eta}{D_1}}
\right)^{\gamma t-\frac{1}{2}}
\\
&&\times K_{\gamma t-\frac{1}{2}}
\left(
|x-x_0|\sqrt{\frac{\eta}{D_1}}
\right),
\end{eqnarray}
where $K_\mu(\cdot)$ is the modified Bessel function of the second kind with index $\mu$ \cite{abramowitz1964}.\footnote{This
function is also referred to as the modified Bessel function of the
third kind in Ref.~\cite{kotz2001}.} In the special case, when $t=\gamma^{-1}$, due to $K_{1/2}(z)=\sqrt{\pi/(2z)}\exp(-z)$, we recover the  pure Laplace PDF
\begin{eqnarray}
\nonumber
P(x,t=\gamma^{-1}|x_0)
=
\frac{1}{2}\sqrt{\frac{\eta}{D_1}}
\exp\left(
-|x-x_0|\sqrt{\frac{\eta}{D_1}}
\right).\\
\end{eqnarray}

{\color{blue}
Equation (4.1.32) and Theorem~4.1.2 of Ref.~\cite{kotz2001} detail the behaviour of the PDF
\eqref{pdf-LM-x0} near the initial position $x_0$. As $x$ approaches $x_0$, the PDF diverges
as $|x-x_0|^{2\gamma t-1}$ for $0<\gamma t<1/2$, and logarithmically for $\gamma t=1/2$. For
$1/2<\gamma t\leq1$, the PDF exhibits a cusp of finite height at $x_0$. For $\gamma t>1$, its
first derivative with respect to $x$ exists and vanishes at $x_0$. A cusp at the initial
position also occurs in the diffusion limit of subdiffusive continuous-time random walks (CTRWs)
\cite{metz2000}, but there the cusp persists for all $t>0$. The different time dependence of
the cusp originates from the behaviour of the clock density $h(\tau,t)$ as $\tau\to0^+$. In
the case of LM, the gamma clock density scales as $h(\tau,t)\simeq\tau^{\gamma t-1}$ at fixed
$t$. Once $\gamma t>1$, this density vanishes at $\tau=0$, suppressing the contribution of
trajectories that have accumulated very little operational time, and the cusp disappears. In
the diffusion limit of a subdiffusive CTRW, the inverse $\alpha$-stable clock density approaches
a finite positive value proportional to $t^{-\alpha}$ as $\tau\to0^+$. The resulting linear cusp
at $x_0$ therefore indeed persists for every finite $t>0$ \cite{metz2000}.}

Using the approximation of the modified Bessel function \cite{wang2025} \footnote{The symbol $\sim$ denotes asymptotic equality.}
\begin{eqnarray}
K_\mu(z)\sim\left\{\begin{array}{ll}\displaystyle\frac{\Gamma(\mu)}{2}\left(
\frac{z}{2}\right)^{-\mu}\exp\left(-\frac{z^2}{4\mu}\right),&z\ll\mu\\[0.4cm]
\displaystyle\sqrt{\frac{\pi}{2z}}e^{-z},&z\gg\mu\end{array}\right.,
\end{eqnarray} 
in the long time limit $t \gg \gamma^{-1}$,  
the PDF~\eqref{pdf-LM-x0} obeys the Gaussian form
\begin{eqnarray} \label{pdf-LM-x0-long}
P(x,t|x_0)
\sim
\sqrt{\frac{\eta}{4\pi \gamma D_1 t}}
\exp\left(
-\frac{\eta (x-x_0)^2}{4\gamma D_1 t}
\right),
\end{eqnarray}
in the central range $|x-x_0| \ll \gamma\sqrt{D_1/\eta}~t$, whereas the far-tail behaviour has the non-Gaussian form
\begin{eqnarray}\label{pdf-LM-x0-fartail}
\nonumber
P(x,t|x_0)
&\sim&
\frac{\sqrt{{\eta}/{D_1}}}{2\Gamma(\gamma t)}
\left(
\frac{|x-x_0|}{2}\sqrt{\frac{\eta}{D_1}}
\right)^{\gamma t-1}\\
&&\times\exp\left(
-|x-x_0|\sqrt{\frac{\eta}{D_1}}
\right),
\end{eqnarray}
in the range $|x-x_0| \gg\gamma\sqrt{D_1/\eta}~ t$, i.e., the tails correspond to a Laplace PDF with a power-law modification.

The characteristic function of LM is 
\textcolor{blue}{
\begin{eqnarray}
\widehat P(k,t|x_0)
=
\left\langle e^{ikx(t)}\right\rangle_{x_0}
=
\int_{-\infty}^{\infty}
e^{ikx}P(x,t|x_0)dx,\nonumber\\
\end{eqnarray}
where $\langle\cdot\rangle_{x_0}$ denotes an ensemble average conditioned on the initial position \(x(0)=x_0\). It}
follows by taking the Fourier transform of Eq.~\eqref{pdf-LM-x0-general}.
Since
\begin{eqnarray}
\widehat G(k,\tau|x_0)
=
\exp\left(ikx_0-D_1k^2\tau\right),    
\end{eqnarray}
we obtain
\begin{eqnarray}\label{LM-characteristic}
\nonumber
\widehat P(k,t|x_0)
&=&
e^{ikx_0}\widetilde h(D_1k^2,t)
=
e^{ikx_0}
\left(
1+\frac{D_1k^2}{\eta}
\right)^{-\gamma t}\\
&=&
\exp\Big(ikx_0-t\Psi(k)\Big),
\end{eqnarray}
where
\begin{eqnarray}\label{LM-characteristic-exponent}
\Psi(k)
=
\gamma\ln\left(
1+\frac{D_1k^2}{\eta}
\right)
\end{eqnarray}
is the "characteristic exponent" of the LM
$L(t)$ in Eq.~\eqref{LM0}.

For the gamma operational time \(\tau(t)\), the first two moments can be obtained in the form
\cite{kozu06}
\begin{eqnarray}\label{eq-gamma-clock-moments}
\left\langle \tau(t)\right\rangle
=
\frac{\gamma t}{\eta},
\qquad
\left\langle \tau^2(t)\right\rangle
=
\frac{\gamma t(\gamma t+1)}{\eta^2}.
\end{eqnarray} In particular, the second moment initially grows linearly in time and
subsequently crosses over to a quadratic time dependence. The variance and standard deviation are
\begin{eqnarray}
\operatorname{Var}[\tau(t)]
=
\frac{\gamma t}{\eta^2},
\qquad
\sigma_\tau(t)
=
\frac{\sqrt{\gamma t}}{\eta},
\end{eqnarray}
respectively. Consequently, the coefficient of variation is
\begin{eqnarray}
\frac{\sigma_\tau(t)}{\langle\tau(t)\rangle}
=
\frac{1}{\sqrt{\gamma t}},
\end{eqnarray}
showing that the relative fluctuations of the operational time decay with time.

We next obtain the moments of LM from the subordinated PDF in
Eq.~(\ref{pdf-LM-x0-general}). Multiplying this PDF by \(x\) and \(x^2\),
respectively, and integrating over the whole real line with the natural boundary conditions $P(|x|\to\infty,t)=0$ gives
\begin{eqnarray}
\left\langle x(t)\right\rangle=x_0,
\end{eqnarray}
and
\begin{eqnarray}
\left\langle x^2(t)\right\rangle
=
x_0^2+2D_1\left\langle\tau(t)\right\rangle
=
x_0^2+\frac{2\gamma D_1}{\eta}t.
\end{eqnarray}
Thus the MSD of LM reads \cite{kozu06}
\begin{eqnarray}\label{msd-LM-x0}
\left\langle [x(t)-x_0]^2\right\rangle
=
\frac{2\gamma D_1}{\eta}t,
\end{eqnarray} i.e., it features the linear-in-time scaling of Fickian diffusion.

{\color{blue}
For a single trajectory of length $T$ (the "measurement time"), the TAMSD
at lag time $\Delta$ is defined as \cite{barkai2012,metz2014a,he2008}
\begin{equation}
\overline{\delta^2(\Delta)}
=
\frac{1}{T-\Delta}\int_0^{T-\Delta}
[x(t+\Delta)-x(t)]^2\,dt,
\quad 0<\Delta<T.
\label{tamsd-definition}
\end{equation}
Since free LM has stationary increments~\cite{kozu06}, its
mean-squared increment (MSI) $\left\langle [x(t+\Delta)-x(t)]^2 \right\rangle$ is independent of
the starting time $t$ and equals the MSD in Eq.~\eqref{msd-LM-x0}
evaluated at $\Delta$. Taking the ensemble average of
Eq.~\eqref{tamsd-definition} therefore gives
\begin{eqnarray}
\nonumber
\left\langle \overline{\delta^2(\Delta)} \right\rangle
&=& \left\langle [x(t+\Delta)-x(t)]^2 \right\rangle \\
\nonumber
&=& \left\langle [x(\Delta)-x_0]^2 \right\rangle\\
&=&\frac{2\gamma D_1}{\eta}\Delta .
\label{mean-tamsd-free-LM}
\end{eqnarray}
Thus, the mean TAMSD grows linearly with the lag time $\Delta$
and is independent of the measurement time $T$.}

\textcolor{blue}{To characterise the  shape of the displacement
PDF, we next calculate the kurtosis. Averaging the
fourth central moment of the Brownian parent process over the
operational time, we find}
\begin{eqnarray}
\left\langle [x(t)-\left\langle x(t)\right\rangle]^4\right\rangle
=
12D_1^2\left\langle\tau^2(t)\right\rangle
=
\frac{12D_1^2\gamma t(\gamma t+1)}{\eta^2}.\nonumber\\
\end{eqnarray}
The corresponding kurtosis is therefore
\begin{eqnarray}\label{kurtosis-LM-x0}
\kappa(t)
=
\frac{
\left\langle
[x(t)-\langle x(t)\rangle]^4
\right\rangle
}{
\left\langle
[x(t)-\langle x(t)\rangle]^2
\right\rangle^2
}
=
3\left(1+\frac{1}{\gamma t}\right).
\end{eqnarray}

% \textcolor{blue}{
% The initial position $x_0$ produces only a spatial shift of the free
% LM distribution. It therefore affects the first moment, the PDF, and, in
% general, the noncentral moments, whereas the displacement moments
% relative to $x_0$, including the MSD and the kurtosis, are independent
% of the initial condition. In particular, the kurtosis is also
% independent of $\eta$, and depends only on the shape
% parameter $\gamma t$.}

The MSD and kurtosis together with the PDFs (\ref{pdf-LM-x0}) show that LM exhibits strong non-Gaussian behaviour at short times and crosses over to Gaussian behaviour at long times, as the kurtosis approaches the Gaussian value $3$. Despite the persistence of Laplace-like far tails, the
kurtosis approaches the Gaussian value because the relative weight of
the tails decreases rapidly with time \cite{wang2025}. In contrast to the crossover behaviour of the PDF shape, the MSD remains linear over the entire time range. This coexistence of a linear MSD and a transiently non-Gaussian displacement PDF is the characteristic signature of BYNG behaviour \cite{chechkin2017,akimoto2026}.

\section{Internal harmonic potential}\label{section3}

We now consider LM under the "internal" harmonic potential, denoted by $x(t)=X(\tau(t))$, which is governed by the Langevin equations
\begin{subequations}\label{eqs-LM-internal}
\begin{eqnarray}
\frac{dX(\tau)}{d\tau}
&=&
-\lambda X(\tau)+\xi(\tau),
\label{eq-diffusivity}
\\
\frac{d\tau(t)}{dt}
&=&
\varepsilon(t).
\label{eq-OU}
\end{eqnarray}
\end{subequations}
Here, $\lambda>0$ denotes the relaxation rate of the parent
OU process with respect to the operational time $\tau$.
$\xi(\tau)$ and
$\varepsilon(t)$ are the white Gaussian noise and gamma noise processes given in Eqs.~\eqref{eqs-LM}. 
We again apply the initial condition $
x(0)=X(0)=x_0.$
In this internal-force construction, both the stochastic motion and the
harmonic relaxation evolve in the operational time $\tau$. Thus, whenever
the gamma clock is temporarily arrested, the particle motion and the
force-induced relaxation are interrupted simultaneously, so that the
confinement acts only during the active periods of the random clock
\cite{wang2025}. In that sense this internal construction is analogous to trapping events in CTRW
processes \cite{metzler2000generalized,scher1975,bouchaud1990}.

From Eqs.~(\ref{eqs-LM-internal}), the parent process is a
standard OU process driven by white Gaussian noise. The internally confined LM~\eqref{eqs-LM-internal} has also been referred to as a subordinated Gaussian OU process in
Refs.~\cite{gajda2023,poczynek2020}, where characteristic functions, absolute
moments, and parameter estimation were investigated. In the present work, we
derive an explicit Hermite spectral representation of the PDF. This
representation is particularly useful because it makes the relaxation law of
the full PDF transparent: each OU eigenmode acquires a gamma subordination
modified decay factor. We further obtain exact expressions for the MSD and
kurtosis, together with their short- and long-time limiting behaviours.

\subsection{PDF}

The PDF of the parent process defined in Eq.~\eqref{eq-diffusivity}, namely the conventional OU process, reads \cite{uhlenbeckOrnstein1930,Risken1984}
\begin{eqnarray}\label{pdf-OU}
\nonumber
G(x,\tau|x_0)
&=&
\sqrt{
\frac{\lambda}
{2\pi D_1\left(1-e^{-2\lambda\tau}\right)}
}
\nonumber\\
&&\times\exp\left(
-\frac{
\lambda\left(x-x_0e^{-\lambda\tau}\right)^2
}{
2D_1\left(1-e^{-2\lambda\tau}\right)
}
\right).
\end{eqnarray}
The PDF of the composite process $x(t)=X(\tau(t))$ is obtained from the
subordination relation~\eqref{pdf-LM-x0-general}, where $G(x,\tau|x_0)$ denotes
the PDF of the OU process in Eq.~\eqref{pdf-OU}, and
the PDF of the gamma subordinator is given by
Eq.~\eqref{pdf-gamma}. Thus, we find
\begin{eqnarray}
\hspace{-1cm}P(x,t|x_0)
&=&
\frac{\eta^{\gamma t}}{\Gamma(\gamma t)}
\sqrt{\frac{\lambda}{2\pi D_1}}
\int_0^\infty
\frac{\tau^{\gamma t-1}e^{-\eta\tau}}
{\sqrt{1-e^{-2\lambda\tau}}}
\nonumber\\
&&\times
\exp\left(
-\frac{
\lambda\left(x-x_0e^{-\lambda\tau}\right)^2
}{
2D_1\left(1-e^{-2\lambda\tau}\right)
}
\right)d\tau .
\label{subordint}
\end{eqnarray}

In order to obtain the explicit PDF, we first introduce the following parameter and dimensionless variables 
\begin{eqnarray}
\alpha=\frac{\lambda}{2D_1},
\quad
r=e^{-\lambda\tau},
\quad
u=\sqrt{\alpha}x, \quad u_0=\sqrt{\alpha}x_0.\nonumber\\
\end{eqnarray}
Then Eq.~\eqref{pdf-OU} can be rewritten as
\begin{eqnarray}
G(x,\tau|x_0)
=
\sqrt{\frac{\alpha}{\pi(1-r^2)}}
\exp\left(
-\frac{(u-r u_0)^2}{1-r^2}
\right).
\end{eqnarray}
We now apply Mehler's formula for Hermite polynomials
\cite{olver2010,Risken1984},
\begin{eqnarray}
\hspace{-1cm}\sum_{n=0}^{\infty}
\frac{r^n}{2^n n!}
&&H_n(u)H_n(u_0)=
\frac{1}{\sqrt{1-r^2}}\nonumber\\
&&\times
\exp\left(
\frac{2ruu_0-r^2(u^2+u_0^2)}
{1-r^2}
\right),
\end{eqnarray}
where $|r|<1$. Substituting this identity yields
\begin{eqnarray}\label{G_internal}
\hspace{-1cm}G(x,\tau|x_0)
&=&
\left(\frac{\alpha}{\pi}\right)^{1/2}
e^{-u^2}\nonumber\\
&&\times
\sum_{n=0}^{\infty}
\frac{r^n}{2^n n!}
H_n(u)H_n(u_0).
\end{eqnarray}
Therefore the PDF of the composite process in Eq.~(\ref{pdf-LM-x0-general}) can be written in the form
\begin{eqnarray}\label{internal-pdf-Hermite}
\nonumber
P(x,t|x_0)
&=&
\frac{\eta^{\gamma t}}{\Gamma(\gamma t)}
\left(\frac{\alpha}{\pi}\right)^{1/2}
e^{-u^2}
\int_0^\infty 
\tau^{\gamma t-1}e^{-\eta\tau}
\\
&&\times
\sum_{n=0}^{\infty}
\frac{e^{-n\lambda\tau}}{2^n n!}
H_n(u)H_n(u_0)~d\tau.
\end{eqnarray}
\textcolor{blue}{Appendix~\ref{app-hermite-convergence} justifies the interchange
of summation and integration. Returning to the original
variables, the displacement PDF} \textcolor{blue}{reads}
\begin{eqnarray}\label{pdf-LM-internal-final}
\nonumber
&&P(x,t|x_0)
=
\left(\frac{\lambda}{2\pi D_1}\right)^{1/2}
\exp\left(-\frac{\lambda x^2}{2D_1}\right)
\\
&&\hspace{0.5cm}\times
\sum_{n=0}^{\infty}
\frac{1}{2^n n!}
H_n\left(\sqrt{\frac{\lambda}{2D_1}}x\right)
H_n\left(\sqrt{\frac{\lambda}{2D_1}}x_0\right)\nonumber\\
&&\hspace{0.5cm}\times
\left(1+\frac{n\lambda}{\eta}\right)^{-\gamma t}.
\end{eqnarray}
\textcolor{blue}{For $\gamma t>1/2$, the series in Eq.~(36) converges
absolutely for all $x$. For $0<\gamma t\leq1/2$,
it converges for $x\neq x_0$ and diverges to $+\infty$
at $x=x_0$. See Appendix~E for details.} 

\textcolor{blue}{Figure~\ref{fig-pdf-internal-xt} compares the Hermite
representation in Eq.~\eqref{pdf-LM-internal-final} with Monte Carlo
simulations at $t=1,2,5$ for $x_0=2$. At $t=1$, the PDF is asymmetric
with a peak near $x_0$. As time increases, the peak shifts toward the
origin and the PDF becomes more symmetric. Excellent agreement is
observed.}

\begin{figure}
\centering
\includegraphics[width=0.9\linewidth]{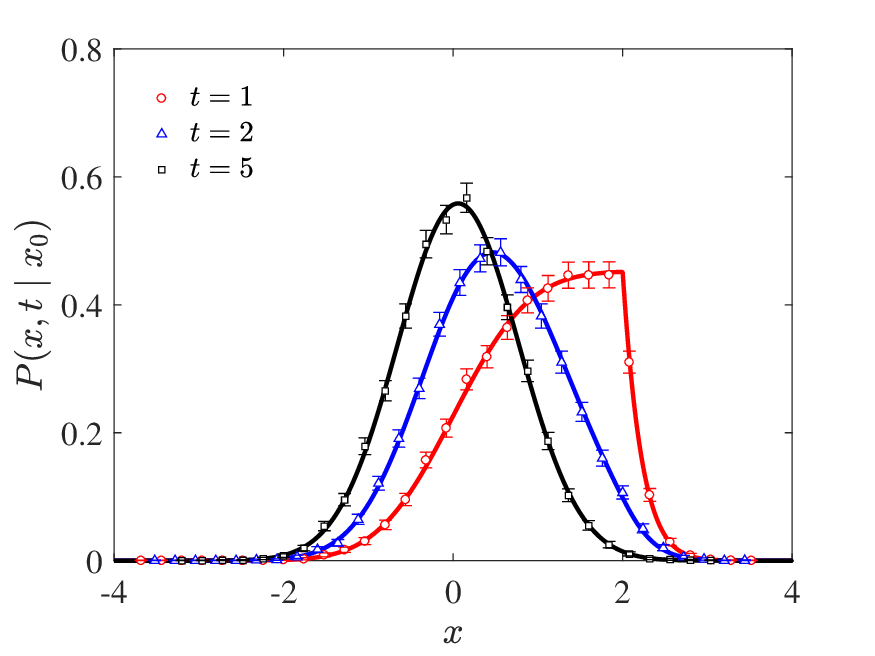}
\caption{\textcolor{blue}{Time-dependent PDF $P(x,t\mid x_0)$ of LM
under the influence of an internal harmonic potential at
$t=1,2,5$ for initial position $x_0=2$.
The solid curves show the Hermite representation in
Eq.~\eqref{pdf-LM-internal-final}, and the symbols denote Monte Carlo
simulation results obtained from Eq.~\eqref{eqs-LM-internal}.
The error bars show pointwise 95\% confidence intervals. Details of the simulation procedure used to generate the trajectories are provided in Appendix~\ref{app-a}. The model parameters are $\lambda=\gamma=\eta=1$ and
$D_1=1/2$. The simulations are performed using
$5\times10^4$ independent trajectories with a physical
time step of $dt=0.01$ and an operational time step
of $d\tau=0.001$.}}
\label{fig-pdf-internal-xt}
\end{figure}

{\color{blue}
To understand the origin of the cusp observed in Fig.~\ref{fig-pdf-internal-xt}, we examine the
large-$|k|$ behaviour of the characteristic function. Taking the Fourier transform of the
subordination integral (\ref{subordint}), we obtain
\begin{eqnarray}
\widehat{P}(k,t|x_0)&=&\frac{\eta^{\gamma t}}{\Gamma(\gamma t)}\int_0^\infty\tau^{\gamma t-1}
\exp\Bigg[-\eta\tau+ikx_0 e^{-\lambda\tau}\nonumber\\
&&\qquad-\frac{D_1 k^2}{2\lambda}\left(1-e^{-2\lambda\tau}\right)\Bigg]d\tau.
\end{eqnarray}
For fixed $t>0$ and $|k|\to\infty$, the dominant contribution to the integral comes from small
operational times. Expanding the exponent about $\tau=0$, we obtain
\begin{equation}
\widehat{P}(k,t|x_0)\sim e^{ikx_0}\left(\frac{\eta}{D_1k^2}\right)^{\gamma t}.
\label{int-cusp}
\end{equation}
Thus, after removing the phase factor $e^{ikx_0}$, the characteristic function has the same
leading large-$|k|$ behaviour as that of free LM in Eq.~(\ref{LM-characteristic}). Consequently,
the local singularity of the PDF at $x=x_0$ is the same as that of free LM (\ref{pdf-LM-x0}).
In Fig.~\ref{fig-pdf-internal-xt}, where $\gamma=1$, the PDF has a cusp at the initial position
$x_0=2$ at $t=1$.}

In the short-time limit $t\to0$, all spectral weights satisfy
$
\left(
1+\frac{n\lambda}{\eta}
\right)^{-\gamma t}
\to
1.
$
Eq.~\eqref{pdf-LM-internal-final} therefore reduces to the form
\begin{eqnarray}
&&\hspace{-0.5cm}P(x,0\mid x_0)
\sim
\left(\frac{\lambda}{2\pi D_1}\right)^{1/2}
\exp\left(
-\frac{\lambda x^2}{2D_1}
\right)
\nonumber\\
&&\times
\sum_{n=0}^{\infty}
\frac{1}{2^n n!}
H_n\left(
\sqrt{\frac{\lambda}{2D_1}}x
\right)
H_n\left(
\sqrt{\frac{\lambda}{2D_1}}x_0
\right).
\label{eq-internal-short-time}
\end{eqnarray}
Using the completeness relation of the Hermite basis \cite{Szego1939},
we recover the initial condition 
\begin{eqnarray}\label{eq-initial}
P(x,0\mid x_0)
=
\delta(x-x_0).
\end{eqnarray}
\textcolor{blue}{Note that the convergence in Eq.~(\ref{eq-initial}) should be
understood in the sense of distributions.
From Eq.~(18), we have
$\langle\tau(t)\rangle=\gamma t/\eta\to0$ as $t\to0$.
Since $\tau(t)\geq0$, Markov's inequality
\cite{billingsley1995} yields, for any $\epsilon>0$,
$
\Pr(\tau(t)\geq\epsilon)
\leq{\langle\tau(t)\rangle}/{\epsilon}
\to0.
$
Thus, $\tau(t)$ converges to zero in probability.
By continuity of the parent OU paths,
$x(t)=X(\tau(t))$ converges in probability to $x_0$.
Since convergence in probability implies convergence
in distribution, we obtain
Eq.~(\ref{eq-initial})
in the sense of distributions as $t\to0$.}

\begin{figure}[htbp]
\centering
\begin{overpic}[width=0.9\linewidth]{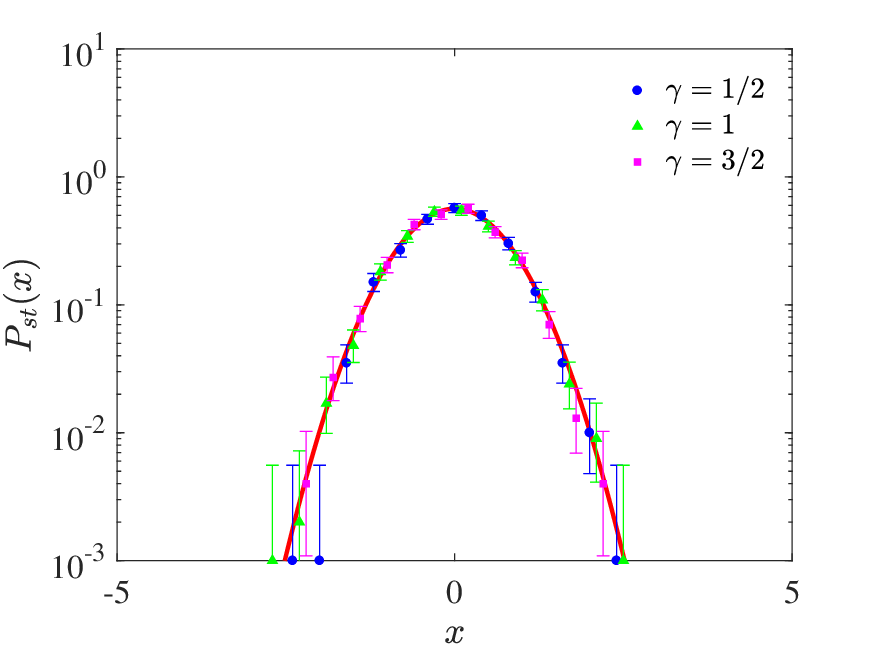}
\put(1,70){\textbf{(a)}}
\end{overpic}
\begin{overpic}[width=0.9\linewidth]{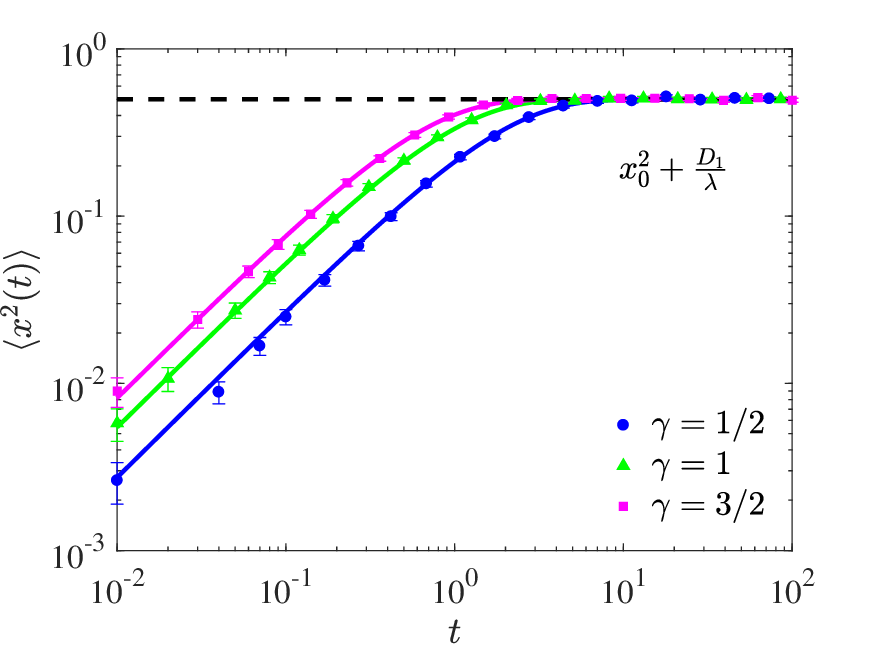}
\put(1,70){\textbf{(b)}}
\end{overpic}
\begin{overpic}[width=0.9\linewidth]{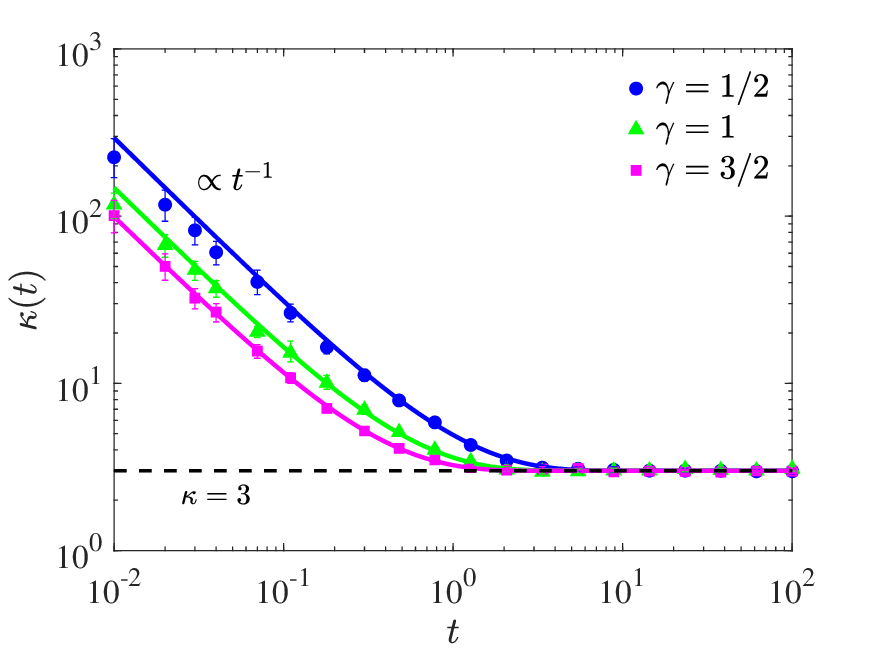}
\put(1,70){\textbf{(c)}}
\end{overpic}
\caption{Laplace motion in an internal harmonic potential Eq.~\eqref{eqs-LM-internal} for $x_0=0$ and
$\gamma=1/2,1,3/2$: (a) the stationary PDF in Eq.~\eqref{st-pdf-LM-internal}, independent of $\gamma$, (b) MSD in Eq.~\eqref{MSD-internal-LM}, and (c) kurtosis in Eq.~\eqref{kurtosis-internal-zero}. The solid coloured curves show the theoretical results. The coloured symbols denote Monte Carlo simulation results obtained from Eq.~\eqref{eqs-LM-internal}. \textcolor{blue}{In panel (a), the symbols
show the PDF estimated at $t=100$, the scatter of the simulation points
about the Gaussian curve is most visible in the left tail, where
the PDF is estimated from few trajectories.} The dashed lines in panels (b) and (c) indicate the stationary MSD and kurtosis, respectively. \textcolor{blue}{The simulations use $10^4$ independent trajectories with
physical time step $dt=0.01$ and operational time step $d\tau=0.001$.} The parameters are $\lambda=\eta=1$, and $D_1=1/2$.  }
\label{figure1}
\end{figure}

In the long-time limit $t\to\infty$, all nonstationary spectral weights vanish,
$
\left(
1+\frac{n\lambda}{\eta}
\right)^{-\gamma t}
\to 0 $ for $
n\geq1,
$
whereas the stationary mode $n=0$ remains unchanged. Therefore, the
PDF approaches the Gaussian shape
\begin{eqnarray}\label{st-pdf-LM-internal}
P_{\mathrm{st}}(x)
=
\sqrt{\frac{\lambda}{2\pi D_1}}
\exp\left(
-\frac{\lambda x^2}{2D_1}
\right).
\end{eqnarray}
This stationary Gaussian PDF coincides with that of the parent OU process and
is independent of the parameters $\gamma$ and $\eta$ of the gamma
subordinator, as also shown in Fig.~\ref{figure1}(a).

\subsection{MSD and TAMSD}
The moments of internally confined LM can be obtained directly from the Hermite expansion~(\ref{pdf-LM-internal-final}) of the PDF, as shown in detail in Appendix~\ref{app-b}. Here, we present an alternative standard derivation of the moments based on the subordination relation.

For the initial condition $x_0$, \textcolor{blue}{the first moment and two-point correlation function  of the parent OU process (\ref{eq-diffusivity}) are
\begin{eqnarray}
\left\langle X(\tau)\right\rangle
&=&
x_0e^{-\lambda\tau},
\label{OU-first-moment}
\end{eqnarray} and
\begin{equation}
\left\langle X(\tau+u)X(\tau)\right\rangle
=
e^{-\lambda u}
\left[
\frac{D_1}{\lambda}
+
\left(x_0^2-\frac{D_1}{\lambda}\right)e^{-2\lambda\tau}
\right].
\label{eq-OU-two-time-moment}
\end{equation}
Then we obtain the second moment and the mean-squared increment (MSI) \cite{wang2026ergodic,wang2026}
\begin{eqnarray}
\label{OU-second-moment}
\left< X^2(\tau)\right>&=&\frac{D_1}{\lambda}+\left(x_0^2-\frac{D_1}{\lambda}\right)e^{-2\lambda
\tau},
\end{eqnarray}
and
\begin{eqnarray}
\left<[X(\tau+u)-X(\tau)]^2\right>&=&\frac{2D_1}{\lambda}(1-e^{-\lambda u})+\left(x_0^2-\frac{D_1}{
\lambda}\right)\nonumber\\
&&\times e^{-2\lambda\tau}(1-e^{-\lambda u})^2.
\label{app-msi-parent-OU}
\end{eqnarray}}

For later use throughout the paper, we introduce the shorthand notation
\begin{eqnarray}\label{An-internal}
A_n(t)
=
\widetilde h(n\lambda,t)
=\int_0^\infty e^{-n\lambda\tau}h(\tau,t)d\tau=
\left(
1+\frac{n\lambda}{\eta}
\right)^{-\gamma t},
\nonumber\\
\end{eqnarray}
for $ n=0,1,2,\ldots$. 
This expression follows from the Laplace transform of the gamma subordinator,
Eq.~\eqref{pdf-gamma-LT}, evaluated at \(s=n\lambda\). At short times,
\begin{eqnarray}\label{An-internal-asy}
A_n(t)
\sim
1-
\gamma t
\ln\left(
1+\frac{n\lambda}{\eta}
\right),
\end{eqnarray}
whereas for \(n\geq 1\) it vanishes in the long-time limit. For \(n=0\), one has
\(A_0(t)=1\), corresponding to the stationary mode.

\textcolor{blue}{Multiplying the PDF in Eq.~(\ref{pdf-LM-x0-general}) by $x$, integrating over the whole real line and using Eq.~\eqref{OU-first-moment},~\eqref{An-internal}, we obtain the first moment of the composite process, 
\begin{eqnarray}\label{mean-internal-LM}
\nonumber
\left\langle x(t)\right\rangle
&=&\int_0^\infty \langle X(\tau)\rangle h(\tau,t)d\tau\nonumber\\
&=&
x_0A_1(t)\nonumber\\
&=&
x_0
\left(
1+\frac{\lambda}{\eta}
\right)^{-\gamma t}.
\end{eqnarray}
Similarly, multiplying the PDF in Eq.~(\ref{pdf-LM-x0-general}) by $x^2$, integrating over the whole real line and applying Eq.~\eqref{OU-second-moment},~\eqref{An-internal}, we get the second moment 
\begin{eqnarray}
\nonumber
\left\langle x^2(t)\right\rangle&=&\int_0^\infty \langle X^2(\tau)\rangle h(\tau,t)\,d\tau\\
&=&
\frac{D_1}{\lambda}
+
\left(
x_0^2-\frac{D_1}{\lambda}
\right)A_2(t)
\nonumber\\
&=& \left<x^2\right>_{\mathrm{st}}+\left(
x_0^2-\left<x^2\right>_{\mathrm{st}}
\right)
\left(
1+\frac{2\lambda}{\eta}
\right)^{-\gamma t},
\label{second-moment-internal-LM}
\end{eqnarray}} where we introduced the stationary value \begin{eqnarray}
\left<x^2\right>_{\mathrm{st}}=\frac{D_1}{\lambda},\label{eq-stationary-value}
\end{eqnarray} reached for $t\to\infty$.
The MSD measured relative to the initial position is
\begin{eqnarray}
&&\left\langle [x(t)-x_0]^2\right\rangle
=
\frac{D_1}{\lambda}\left[1-A_2(t)\right]
+
x_0^2\left[1+A_2(t)-2A_1(t)\right]
\nonumber\\
&&\hspace{1cm}=
\frac{D_1}{\lambda}
\left[
1-
\left(1+\frac{2\lambda}{\eta}\right)^{-\gamma t}
\right]
\nonumber\\
&&\hspace{1cm}\quad+
x_0^2
\left[
1+
\left(1+\frac{2\lambda}{\eta}\right)^{-\gamma t}
-
2\left(1+\frac{\lambda}{\eta}\right)^{-\gamma t}
\right].
\label{MSD-internal-LM}
\end{eqnarray}

In the short-time limit, using the expansion of \(A_n(t)\) in
Eq.~\eqref{An-internal-asy}, Eq.~\eqref{MSD-internal-LM} becomes
\begin{eqnarray}
\left\langle
\left[
x(t)-x_0
\right]^2
\right\rangle
&\sim&
\gamma
\Bigg[
\frac{D_1}{\lambda}
\ln\left(
1+\frac{2\lambda}{\eta}
\right)
\nonumber\\
&&+
x_0^2
\ln\left(
\frac{
\left(1+\lambda/\eta\right)^2
}{
1+2\lambda/\eta
}
\right)
\Bigg]t .
\label{MSD-internal-short}
\end{eqnarray}
\textcolor{blue}{The logarithm multiplying $x_0^2$ is nonnegative,
since $(1+\lambda/\eta)^2\geq1+2\lambda/\eta$ with equality
only at $\lambda=0$.} Thus, the internally confined LM displays a linear short-time growth of the
MSD relative to the initial position. In the long-time limit, \(A_n(t)\to0\) for
all \(n\geq1\), and Eq.~\eqref{MSD-internal-LM} yields
\begin{eqnarray}
\left\langle
\left[
x(t)-x_0
\right]^2
\right\rangle
\sim
x_0^2+\frac{D_1}{\lambda},
\label{internal-msd-stationary}
\end{eqnarray}  The approach to this long-time limit is exponential. For a general initial
position $x_0\neq 0$, the slowest relaxation is governed by
$A_1(t)=(1+\lambda/\eta)^{-\gamma t}
=\exp[-\gamma t\ln(1+\lambda/\eta)]$, with the relaxation rate
$\gamma\ln(1+\lambda/\eta)$. For $x_0=0$, the leading relaxation is instead
governed by $A_2(t)=(1+2\lambda/\eta)^{-\gamma t}
=\exp[-\gamma t\ln(1+2\lambda/\eta)]$, with the relaxation rate
$\gamma\ln(1+2\lambda/\eta)$.
The additive \(x_0^2\) contribution arises because the displacement is measured relative to the fixed starting position \(x_0\). An analogous initial-condition dependence has also been reported for fractional OU processes \cite{wang2026ergodic,yousof}. Fig.~\ref{figure1}(b) shows the MSD of the internally confined LM for
\(x_0=0\), demonstrating good agreement between the simulations and the
theoretical prediction.

\textcolor{blue}{With the help of Eqs.~\eqref{app-msi-parent-OU} and~\eqref{An-internal}, we
obtain the MSI
\begin{eqnarray}
\nonumber
&&\hspace{0.5cm}\left<[x(t+\Delta)-x(t)]^2\right>\\
\nonumber
&&=\int_0^\infty d\tau\,h(\tau,t)\int_0^\infty du\,h(u,\Delta)\left<[X(\tau+u)-X(\tau)]^2\right>\\
\nonumber
&&=\frac{2D_1}{\lambda}\left[1-A_1(\Delta)\right]\\
&&\quad+\left(x_0^2-\frac{D_1}{\lambda}\right)A_2(t)\left[1-2A_1(\Delta)+A_2(\Delta)\right].
\label{internal-msi}
\end{eqnarray}
Taking $t\to\infty$ in Eq.~\eqref{internal-msi} and using $A_2(t)\to0$ from Eq.~\eqref{An-internal},
we obtain the stationary MSI
\begin{eqnarray}
\nonumber
\lim_{t\to\infty}\left<[x(t+\Delta)-x(t)]^2\right>=\frac{2D_1}{\lambda}\big[1-(1+\lambda/\eta)^{
-\gamma\Delta}\big].\\
\label{st-internal-msi}
\end{eqnarray}
}

\textcolor{blue}{To obtain the mean TAMSD, we average Eq.~\eqref{internal-msi} over time
$t$ according to Eq.~\eqref{tamsd-definition}. Only $A_2(t)$
depends on $t$, and its time average is
\begin{equation}
\frac{1}{T-\Delta}\int_0^{T-\Delta} A_2(t)\,dt
=
\frac{1-A_2(T-\Delta)}
{\gamma(T-\Delta)\ln(1+2\lambda/\eta)} .
\end{equation}
Thus, the mean TAMSD is
\begin{align}
\left\langle\overline{\delta^2(\Delta)}\right\rangle
&=\frac{2D_1}{\lambda}[1-A_1(\Delta)]
\nonumber\\
&\quad
+\left(x_0^2-\frac{D_1}{\lambda}\right)
[1-2A_1(\Delta)+A_2(\Delta)]
\nonumber\\
&\qquad\times
\frac{1-A_2(T-\Delta)}
{\gamma(T-\Delta)\ln(1+2\lambda/\eta)} .
\label{app-tamsd-internal-exact}
\end{align}
For short lag times $\Delta\to0$,
expanding $A_1(\Delta)$ and $A_2(\Delta)$ in
Eq.~\eqref{app-tamsd-internal-exact} gives
\begin{align}
\lim_{\Delta\to0}
\frac{\langle\overline{\delta^2(\Delta)}\rangle}{\Delta}
&=\frac{2\gamma D_1}{\lambda}
\ln\left(1+\frac{\lambda}{\eta}\right)
\notag\\
&\quad+
\left(x_0^2-\frac{D_1}{\lambda}\right)
\frac{1-A_2(T)}{T}
\notag\\
&\qquad\times
\left[
\frac{2\ln(1+\lambda/\eta)}{\ln(1+2\lambda/\eta)}-1
\right].
\label{app-tamsd-internal-short}
\end{align}
Thus, the mean TAMSD grows linearly with $\Delta$ at short lag
times.}

\begin{figure}
\includegraphics[width=0.9\linewidth]{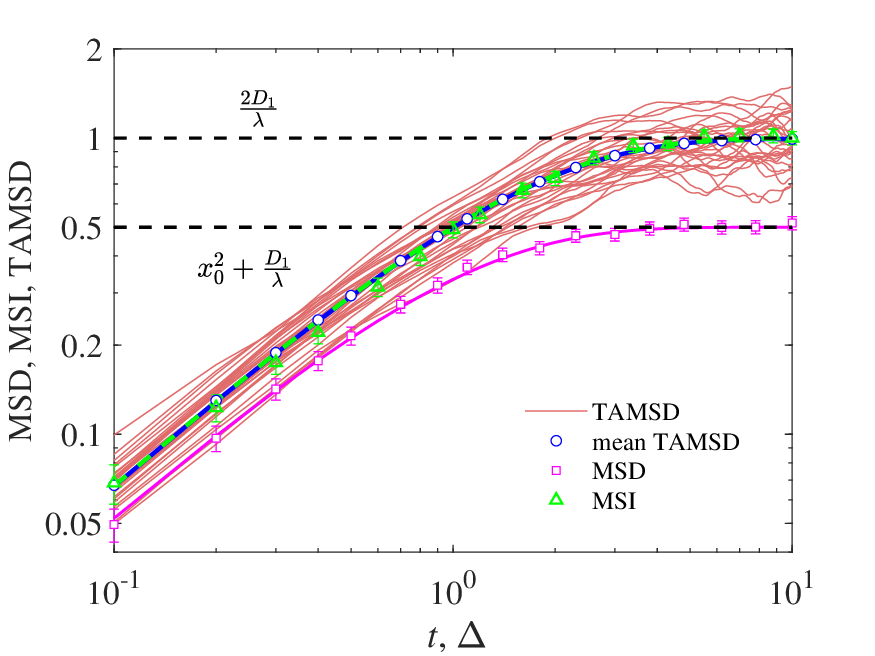}
\caption{\textcolor{blue}{MSD, MSI, and TAMSD of Laplace motion in an
\textit{internal} harmonic potential. Magenta squares show the ensemble
MSD at time $t$, green triangles show the MSI at lag $\Delta$ for  starting time $t=10$, and blue circles show the mean TAMSD at
lag $\Delta$. The curves of the same colons show the corresponding
analytical results from Eqs.~\eqref{MSD-internal-LM},
\eqref{internal-msi}, and
\eqref{app-tamsd-internal-exact}, respectively.
The simulations use $3000$ independent trajectories of duration $T=100$.
Thin red curves show the individual TAMSDs of $30$ of these trajectories.
The parameters are $x_0=0$, $\lambda=\gamma=\eta=1$, and $D_1=1/2$.}}
\label{fig-tamsd-internal}
\end{figure}

\textcolor{blue}{For $T\to\infty$, we have
\begin{eqnarray}
\nonumber
\lim_{T\to\infty}\left\langle\overline{\delta^2(\Delta)}\right\rangle
&=&\frac{2D_1}{\lambda}[1-A_1(\Delta)] \\
&=&\frac{2D_1}{\lambda}\bigg[1-\exp\left(-\gamma\Delta\ln(1+\lambda/\eta)\right)\bigg],\nonumber\\
\label{app-tamsd-internal-long-record}
\end{eqnarray}
which equals the stationary MSI in Eq.~\eqref{st-internal-msi} and approaches the plateau value $2D_1/\lambda$ for
$\Delta\gg[\gamma\ln(1+\lambda/\eta)]^{-1}$. The plateau is twice
the stationary second moment given in Eq.~\eqref{eq-stationary-value}. Figure~\ref{fig-tamsd-internal} shows that, for $x_0=0$, the mean
TAMSD approaches $2D_1/\lambda$ at large lag times,
twice the plateau $D_1/\lambda$ of the ensemble MSD. At $\Delta=10$,
the mean TAMSD is already close to its plateau, while
the values obtained from individual trajectories of $T=100$ still differ from one trajectory to another.}

\subsection{Higher-order statistics}

Using the Wick-Isserlis theorem \cite{isserlis1918,wick1950}, the third
and fourth moments of the parent OU process are
\begin{eqnarray}
\left\langle X^3(\tau)\right\rangle
&=&
3x_0\frac{D_1}{\lambda}e^{-\lambda\tau}
+
\left(
x_0^3
-
3x_0\frac{D_1}{\lambda}
\right)e^{-3\lambda\tau}
\end{eqnarray}
and
\begin{eqnarray}
\left\langle X^4(\tau)\right\rangle
&=&
3\left(
\frac{D_1}{\lambda}
\right)^2
+
6\frac{D_1}{\lambda}
\left(
x_0^2-\frac{D_1}{\lambda}
\right)e^{-2\lambda\tau}
\nonumber\\
&&+
\left[
x_0^4
-
6x_0^2\frac{D_1}{\lambda}
+
3\left(
\frac{D_1}{\lambda}
\right)^2
\right]e^{-4\lambda\tau}.
\end{eqnarray}
Averaging over the gamma operational time gives the corresponding moments of
the internally confined LM,
\begin{eqnarray}
\left\langle x^3(t)\right\rangle
&=&
3x_0\frac{D_1}{\lambda}A_1(t)
+
\left(
x_0^3
-
3x_0\frac{D_1}{\lambda}
\right)A_3(t),
\label{internal-third-moment}
\end{eqnarray}
and
\begin{eqnarray}
\left\langle x^4(t)\right\rangle
&=&
3\left(
\frac{D_1}{\lambda}
\right)^2
+
6\frac{D_1}{\lambda}
\left(
x_0^2-\frac{D_1}{\lambda}
\right)A_2(t)
\nonumber\\
&&+
\left[
x_0^4
-
6x_0^2\frac{D_1}{\lambda}
+
3\left(
\frac{D_1}{\lambda}
\right)^2
\right]A_4(t).
\label{internal-fourth-moment-general}
\end{eqnarray}

\textcolor{blue}{The first two moments in
Eqs.~\eqref{mean-internal-LM} and~\eqref{second-moment-internal-LM}
give the second central moment}
\begin{eqnarray}
\mu_2(t)&=&\left<\left[x(t)-\left< x(t)\right>\right]^2\right>\nonumber\\
&=&\frac{D_1}{\lambda}\left[1-A_2(t)\right]+x_0^2\left[A_2(t)-A_1^2(t)\right],
\label{internal-central-second-moment}
\end{eqnarray}
the third central moment is
\begin{eqnarray}
\mu_3(t)&=&x_0\Bigg[\left(x_0^2-\frac{3D_1}{\lambda}\right)A_3(t)\nonumber\\
&&-3\left(x_0^2-\frac{D_1}{\lambda}\right)A_1(t)A_2(t)+2x_0^2A_1^3(t)\Bigg],
\end{eqnarray}
and the fourth central moment is
\begin{eqnarray}
\mu_4(t)&=&\left<\left[x(t)-\langle x(t)\rangle\right]^4\right>\nonumber\\
&=&x_0^4\left[A_4(t)-4A_1(t)A_3(t)+6A_1^2(t)A_2(t)-3A_1^4(t)\right]\nonumber\\
\nonumber
&&+6x_0^2\frac{D_1}{\lambda}\left[A_2(t)-A_4(t)-A_1^2(t)+2A_1(t)A_3(t)\right.\\
&&\left.-A_1^2(t)A_2(t)\right]\nonumber\\
&&+3\left(\frac{D_1}{\lambda}\right)^2\left[1-2A_2(t)+A_4(t)\right].
\label{internal-central-fourth-moment}
\end{eqnarray}

The asymmetry of the displacement PDF can then be quantified by the skewness,
\begin{equation}
{s}(t)=\frac{\mu_3(t)}{\mu_2^{3/2}(t)}.
\end{equation}
Thus, the internal force construction generally exhibits a nonzero transient skewness for
$x_0\neq0$. In the stationary limit, however, $\mu_3(t)\to0$ and the skewness vanishes.

\begin{figure}
\centering
\includegraphics[width=0.9\linewidth]{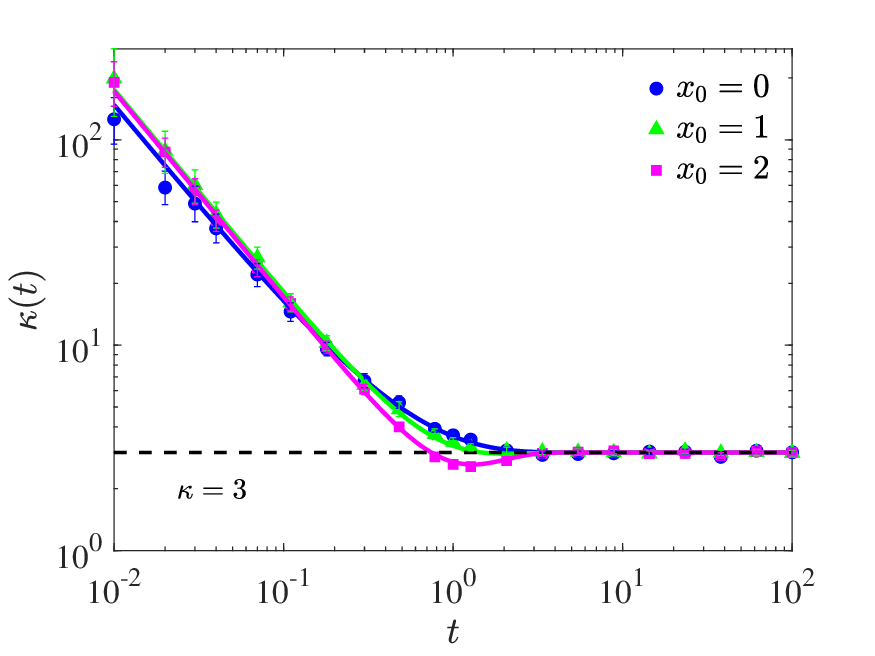}
\caption{\textcolor{blue}{Kurtosis $\kappa(t)$ under internal
harmonic confinement for $x_0=0,1,2$. The solid curves are obtained
from Eq.~\eqref{eq-kur} using the central moments in
Eqs.~\eqref{internal-central-second-moment}
and~\eqref{internal-central-fourth-moment}. The symbols denote the corresponding
Monte Carlo simulation results that
estimates from $10^4$ independent trajectories for each $x_0$.
The dashed line marks the stationary value $\kappa=3$.
The parameters are $\lambda=\gamma=\eta=1$ and $D_1=1/2$.}}
\label{fig-kurtosis-internal-x0}
\end{figure}

Deviations from Gaussianity can be characterised by the kurtosis
\begin{eqnarray}
\kappa(t)\label{eq-kur}
=
\frac{\mu_4(t)}{\mu_2^2(t)}.
\end{eqnarray}
Remarkably, for a general initial position \(x_0\), both $\mu_4(t)$ and $\mu_2(t)$ depend on
\(x_0\). Consequently, the kurtosis of the internally confined LM is initial-condition dependent. \textcolor{blue}{Figure~\ref{fig-kurtosis-internal-x0} shows the dependence of the kurtosis on the initial position $x_0$ for internally
confined LM.}
In the short-time limit \(t\to0\), using the expansion of \(A_n(t)\) in Eq.~(\ref{An-internal-asy}), we obtain
\begin{eqnarray}
\mu_2(t)&\sim&\gamma\Bigg[\frac{D_1}{\lambda}\ln\left(1+\frac{2\lambda}{\eta}\right)\nonumber\\
&&+x_0^2\ln\left(\frac{\left(1+\lambda/\eta\right)^2}{1+2\lambda/\eta}\right)\Bigg]t.
\end{eqnarray}
\textcolor{blue}{The short-time growth of the variance is thus the same as that of the MSD in
Eq.~\eqref{MSD-internal-short}.} Similarly, the fourth central moment has the leading behaviour
\begin{widetext}
\begin{eqnarray}
\mu_4(t)\sim\gamma&&\Bigg\{x_0^4\Bigg[4\ln\left(1+\frac{\lambda}{\eta}\right)-6\ln\left(1+\frac{2
\lambda}{\eta}\right)+4\ln\left(1+\frac{3\lambda}{\eta}\right)-\ln\left(1+\frac{4\lambda}{\eta}
\right)\Bigg]\nonumber\\
&&+6x_0^2\frac{D_1}{\lambda}\Bigg[2\ln\left(1+\frac{\lambda}{\eta}\right)-2\ln\left(1+\frac{3
\lambda}{\eta}\right)+\ln\left(1+\frac{4\lambda}{\eta}\right)\Bigg]\nonumber\\
&&+3\left(\frac{D_1}{\lambda}\right)^2\Bigg[2\ln\left(1+\frac{2\lambda}{\eta}\right)-\ln\left(
1+\frac{4\lambda}{\eta}\right)\Bigg]\Bigg\}t.
\end{eqnarray}
\end{widetext}
Thus, both the second and fourth central moments grow linearly in time to leading order and the
kurtosis is approximated by
\begin{eqnarray}
\label{internal-kurtosis-short-general}
\kappa(t)\sim Ct^{-1},
\end{eqnarray}
with the coefficient $C$ depending on $x_0$, $D_1$, $\lambda$, $\gamma$, and $\eta$. The
internally confined LM therefore exhibits a strongly non-Gaussian transient PDF at short times.
\textcolor{blue}{For $x_0=0$, the short-time proportionality coefficient  is
\begin{equation}
C=\frac{3\,[2\ln(1+2\lambda/\eta)-\ln(1+4\lambda/\eta)]}{\gamma\,[\ln(1+2\lambda/\eta)]^2}.
\end{equation}
Using the Taylor expansion $\ln(1+z)\sim z-{z^2}/{2}$ for $z\to0$, we see that
\begin{eqnarray}
\label{in_LM_kurtosis-short}
\kappa(t)\sim \frac{3}{\gamma t}
\end{eqnarray}
for $ \lambda/\eta\ll1$. In this regime the leading short-time kurtosis agrees with the free
LM result in Eq.~\eqref{kurtosis-LM-x0}.} In the long-time limit \(t\to\infty\), as
\textcolor{blue}{$A_n(t)\to0$ for all $n\geq1$}, the kurtosis approaches the Gaussian value,
\begin{eqnarray}
\label{internal-kurtosis-stationary}
\kappa(t)\sim3.
\end{eqnarray}
Thus, although the initial position \(x_0\) affects the transient central
moments and the transient kurtosis, it does not affect the kurtosis at long times, as expected. The stationary
kurtosis is also independent of the gamma subordinator parameters \(\gamma\)
and \(\eta\), in agreement with the Gaussian stationary PDF in
Eq.~\eqref{st-pdf-LM-internal}.

In particular, when $x_0=0$,  Eqs.~\eqref{internal-central-second-moment}
and \eqref{internal-central-fourth-moment} then reduce to
\begin{eqnarray}
\mu_2(t)
&=&
\frac{D_1}{\lambda}
\left[
1-A_2(t)
\right],
\\
\mu_4(t)
&=&
3\left(
\frac{D_1}{\lambda}
\right)^2
\left[
1-2A_2(t)+A_4(t)
\right],
\end{eqnarray}
and the kurtosis becomes
\begin{eqnarray}
\kappa(t)
&=&
3
\frac{
1-2A_2(t)+A_4(t)
}{
\left[
1-A_2(t)
\right]^2
}
\nonumber\\
&=&
3
\frac{
1
-
2\left(
1+\dfrac{2\lambda}{\eta}
\right)^{-\gamma t}
+
\left(
1+\dfrac{4\lambda}{\eta}
\right)^{-\gamma t}
}{
\left[
1-
\left(
1+\dfrac{2\lambda}{\eta}
\right)^{-\gamma t}
\right]^2
}.
\label{kurtosis-internal-zero}
\end{eqnarray}
% Equivalently,
% \begin{eqnarray}
% \kappa(t)-3
% =
% 3
% \frac{
% A_4(t)-A_2^2(t)
% }{
% \left[
% 1-A_2(t)
% \right]^2
% }.
% \end{eqnarray}
% Since $A_4(t)>A_2^2(t)$ for $t>0$, the kurtosis satisfies
% \begin{eqnarray}
% \kappa(t)>3,
% \qquad t>0,
% \end{eqnarray}
% and approaches the Gaussian value from above.
Figure \ref{figure1}(c) shows the temporal evolution of the kurtosis
for $x_0=0$. At short times, the kurtosis reflects the strongly
non-Gaussian transient PDF generated by the gamma
subordinator, whereas at long times it approaches the stationary
Gaussian value.

\section{External harmonic potential}\label{section4}

We next consider LM under an "external" harmonic potential, where the dynamics is governed by an LM-driven OU process,
\begin{eqnarray}
dx(t)
=
-\lambda x(t)dt
+
dL(t), 
\label{LM-external}
\end{eqnarray} with the formal solution  
\begin{eqnarray}
x(t)
=
x_0e^{-\lambda t}
+
\int_0^t
e^{-\lambda(t-s)}dL(s).\label{solution-LM-external}
\end{eqnarray}
Here, $\lambda>0$ denotes the physical-time relaxation rate associated
with the external harmonic confinement. The initial position is $x(0)=x_0$.
$L(t)$ denotes an LM defined in Eq.~(\ref{LM0}), for which we adopt the choice
$L(0)=0$. This choice entails no
loss of generality because the Langevin equation depends only on the
increments $dL(t)$. Indeed, any deterministic initial offset $L(0)$ can
be absorbed into the shifted process $\widetilde L(t)=L(t)-L(0)$, for
which $d\widetilde L(t)=dL(t)$, and therefore does not affect the
stochastic dynamics.  In this external-force formulation, the harmonic relaxation proceeds continuously in physical time, independently of the random clock governing the LM noise. Hence, even when the random clock is temporarily arrested, the force remains active and continuously drives the particle toward the centre of the potential. This physical distinction between forces acting in operational time and in physical time parallels the internal- and external-drift constructions discussed in Ref.~\cite{wang2025}.

LM-driven OU processes have also been considered in
Ref.~\cite{sabino2020}, where the main objective was to develop exact
simulation schemes and to apply them to the pricing of energy derivatives.
This class of processes is mathematically related to the external construction
studied here, since symmetric variance-gamma noise corresponds to LM. However, the physical consequences of the harmonic confinement, in particular the structure of the PDF
and the limiting behaviour of the relevant statistical quantities, were not
analysed there. In the present work, \textcolor{blue}{ we obtain the far-tail asymptotics of the
stationary PDF and compare the relaxation and stationary statistics
under internal and external confinement.} These results show that the external
construction leads to a non-Gaussian stationary state, in sharp contrast to
the Gaussian stationary state obtained for the internal construction above.

\subsection{PDF}

% \textcolor{blue}{Here, the driving LM is taken to satisfy $L(0)=0$, and its
% increments are characterised by the characteristic exponent
% $\Psi(k)$ given in Eq.~\eqref{LM-characteristic-exponent}.}

Since $L(t)$ is a L{\'e}vy process \cite{applebaum2009}, the characteristic function of
the stochastic integral in Eq.~\eqref{solution-LM-external} follows from
the standard formula for deterministic integrals with respect to
L{\'e}vy processes \cite{applebaum2009,rajput1989}. Taking into account
the deterministic contribution $x_0e^{-\lambda t}$, we obtain
\begin{eqnarray}
\hspace{-1cm}\widehat{P}(k,t|x_0)
&=&
\exp\left(
ikx_0e^{-\lambda t}
\right)\nonumber\\
&&\times
\exp\left(
-
\int_0^t
\Psi\left(
ke^{-\lambda(t-s)}
\right)ds
\right).
\label{LM-external-Fourier}
\end{eqnarray}
Here, $\Psi(k)$ is the characteristic exponent of the free LM
increments defined by Eq.~\eqref{LM-characteristic-exponent}. Thus, the exact characteristic function has the form
\begin{eqnarray}
&&\hspace{-1cm}\widehat{P}(k,t|x_0)=\exp\left(ikx_0e^{-\lambda t}\right)\nonumber\\
&&\hspace{-0.5cm}\times\exp\Bigg(-\gamma\int_0^t\ln\left(1+\frac{D_1k^2}{\eta}e^{-2\lambda(t-s)}
\right)ds\Bigg).
\label{exchar}
\end{eqnarray}

To evaluate the integral, we employ the dilogarithm function
\cite{maximon2003,lewin1981},
\begin{eqnarray}
\mathrm{Li}_2(z)=-\int_0^z\frac{\ln(1-\xi)}{\xi}d\xi.
\end{eqnarray}
Using this definition, we obtain the identity
\begin{eqnarray}
\int_0^t
\ln\left(
1+ae^{-bu}
\right)du
=
\frac{
\operatorname{Li}_2\left(-ae^{-bt}\right)
-
\operatorname{Li}_2(-a)
}{b}.
\end{eqnarray}
After the change of variables $u=t-s$, with
\begin{eqnarray}
a=\frac{D_1k^2}{\eta},
\qquad
b=2\lambda,
\end{eqnarray}
we obtain the exact characteristic function
\begin{eqnarray}
&&\widehat{P}(k,t|x_0)
=
\exp\left(
ikx_0e^{-\lambda t}
\right)
\nonumber\\
&&\times
\exp\Bigg(
\frac{\gamma}{2\lambda}
\operatorname{Li}_2\left(
-\frac{D_1k^2}{\eta}
\right)
-
\frac{\gamma}{2\lambda}
\operatorname{Li}_2\left(
-\frac{D_1k^2}{\eta}
e^{-2\lambda t}
\right)
\Bigg).\nonumber\\
\label{characteristic-function-LM-external}
\end{eqnarray}

\begin{figure}
\centering
\includegraphics[width=0.9\linewidth]{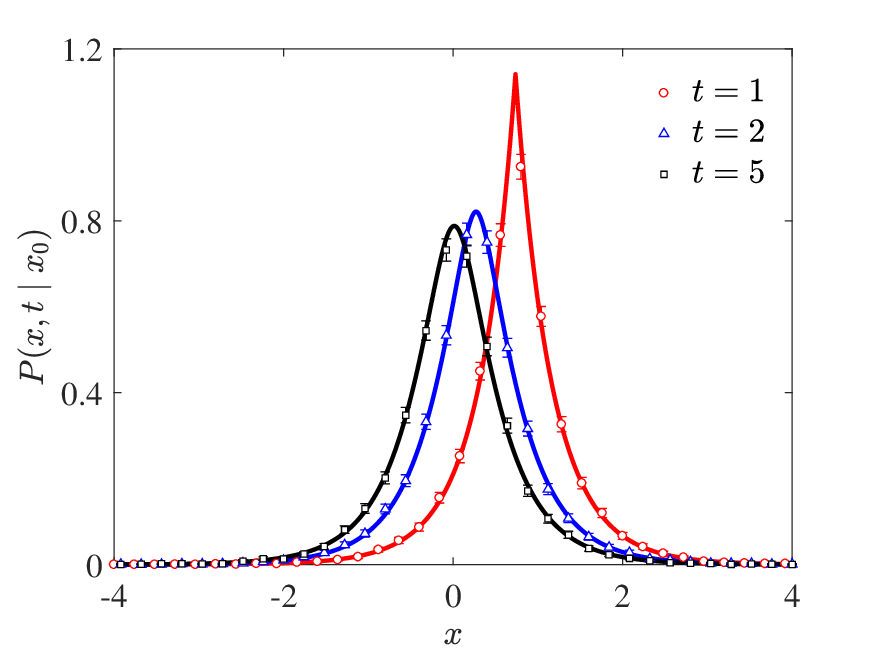}
\caption{\textcolor{blue}{Time-dependent PDF $P(x,t\mid x_0)$ of LM
under the influence of an \textit{external} harmonic potential at
$t=1,2,5$ for initial position $x_0=2$.
The solid curves are obtained by numerical evaluation of the inverse
Fourier integral in Eq.~\eqref{pdf-LM-external-time} using the
characteristic function in Eq.~\eqref{characteristic-function-LM-external}.
The symbols denote Monte Carlo simulation results obtained from
Eq.~\eqref{LM-external}.
The simulations use $5\times10^4$ independent trajectories with
physical time step $dt=0.01$ and operational time step $d\tau=0.001$. The parameters are $\lambda=\gamma=\eta=1$ and $D_1=1/2$.}}
\label{fig-pdf-external-xt}
\end{figure}

The corresponding PDF of the LM-driven OU process is
obtained by the inverse Fourier transform of expression~\eqref{characteristic-function-LM-external},
\begin{eqnarray}\label{pdf-LM-external-time}
P(x,t|x_0)
=
\frac{1}{2\pi}
\int_{-\infty}^{\infty}
e^{-ikx}
\widehat{P}(k,t|x_0)dk.
\end{eqnarray}
\textcolor{blue}{Figure~\ref{fig-pdf-external-xt} compares the PDF
obtained from Eq.~\eqref{pdf-LM-external-time} with Monte Carlo
simulations for the same parameters and times as in
Fig.~\ref{fig-pdf-internal-xt}. Under external confinement, the PDF
is symmetric about $x_0e^{-\lambda t}$ at each time, as follows from
Eq.~\eqref{characteristic-function-LM-external}. This centre of
symmetry approaches the origin as time increases.
To examine the behaviour of the PDF near its centre of symmetry, $x_0e^{-\lambda t}$, we consider
Eq.~(\ref{exchar}) at fixed $t>0$ in the limit $|k|\to\infty$. Since $0\leq s\leq t$, the expansion
reads
\begin{eqnarray}
&&\ln\left(1+\frac{D_1k^2}{\eta}e^{-2\lambda(t-s)}\right)\nonumber\\
&&=\ln\left(\frac{D_1k^2}{\eta}\right)-2\lambda(t-s)
\nonumber\\ 
&&\quad+\ln\left(1+\frac{\eta e^{2\lambda(t-s)}}{D_1k^2}\right)\nonumber\\
&&\sim\ln\left(\frac{D_1k^2}{\eta}\right)-2\lambda(t-s).
\end{eqnarray}
Integrating over $s$, we obtain
\begin{equation}
e^{-ikx_0e^{-\lambda t}}\widehat{P}(k,t|x_0)\sim e^{\gamma\lambda t^2}\left(\frac{\eta}{D_1k^2}
\right)^{\gamma t}. 
\end{equation}
The centred characteristic function thus has the same large-$|k|$ power law as that of free LM
(\ref{LM-characteristic}). Consequently, the leading singular term of the PDF near $x=x_0e^{-
\lambda t}$ has the same form as that of the free propagator (\ref{pdf-LM-x0}) near $x=x_0$,
with its amplitude multiplied by $e^{\gamma\lambda t^2}$. For the parameters in
Fig.~\ref{fig-pdf-external-xt}, the PDF exhibits a linear cusp at $x=x_0e^{-\lambda t}$ for $t=1$.}

Taking the long-time limit $t\to\infty$, we 
obtain the stationary characteristic function
\begin{eqnarray}
\widehat{P}_{\mathrm{st}}(k)
=
\exp\left(
\frac{\gamma}{2\lambda}
\operatorname{Li}_2\left(
-\frac{D_1k^2}{\eta}
\right)
\right),
\label{st-characteristic-function-LM-external}
\end{eqnarray}
\textcolor{blue}{which is independent
of $x_0$ and satisfies $\widehat P_{\rm st}(0)=1$ since
$\operatorname{Li}_2(0)=0$.} The corresponding stationary PDF is
\begin{eqnarray}
P_{\mathrm{st}}(x)
=
\frac{1}{2\pi}
\int_{-\infty}^{\infty}
e^{-ikx}
\widehat{P}_{\mathrm{st}}(k)dk.
\label{eq-external-pdf}
\end{eqnarray}
Since this inverse Fourier transform cannot, in general, be evaluated in closed form, we analyse its far-tail behaviour in the limit $|x|\to\infty$.

\begin{figure}
\begin{overpic}[width=0.9\linewidth]{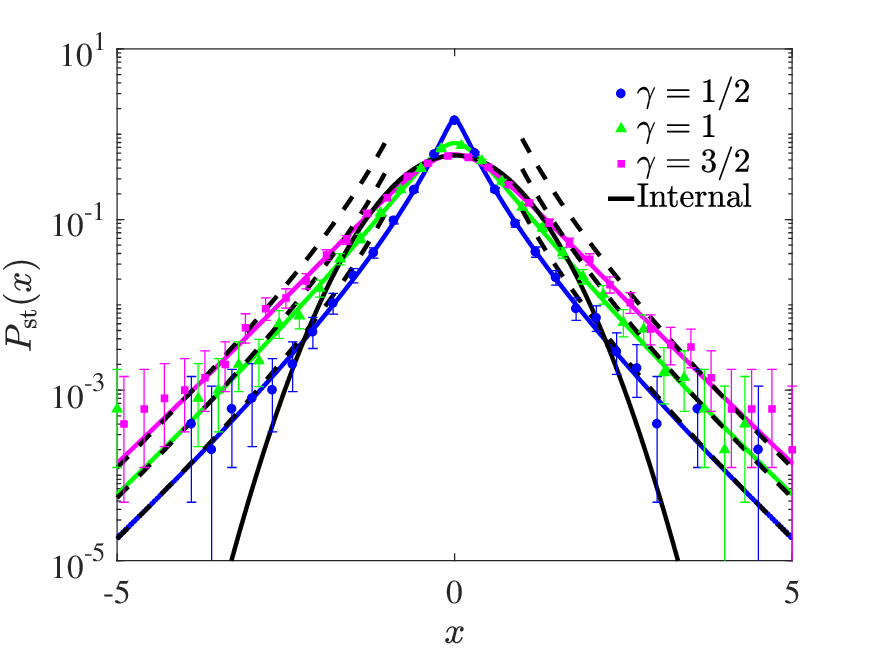}
\put(1,70){\textbf{(a)}}
\end{overpic}
\begin{overpic}[width=0.9\linewidth]{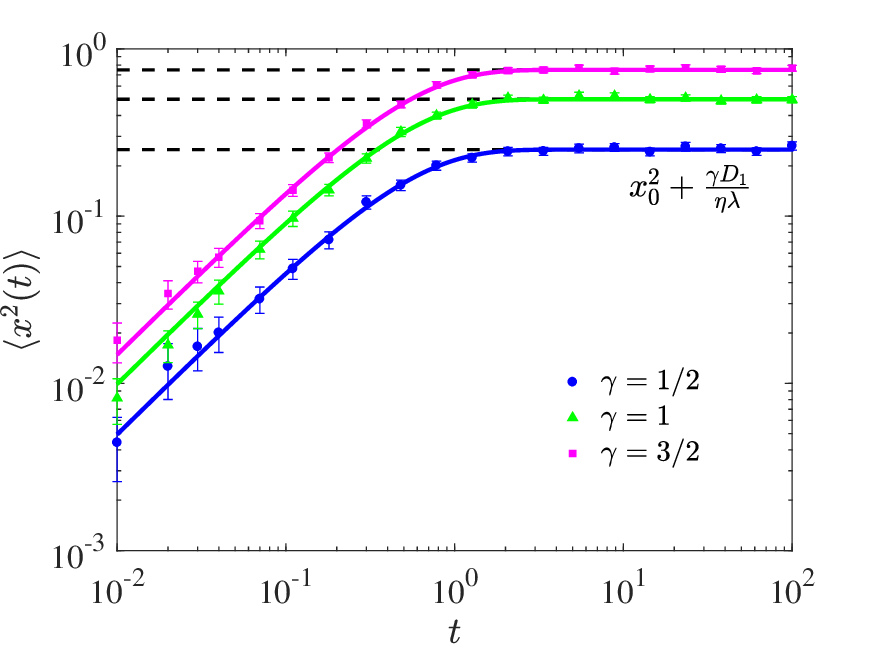}
\put(1,70){\textbf{(b)}}
\end{overpic}
\begin{overpic}[width=0.9\linewidth]{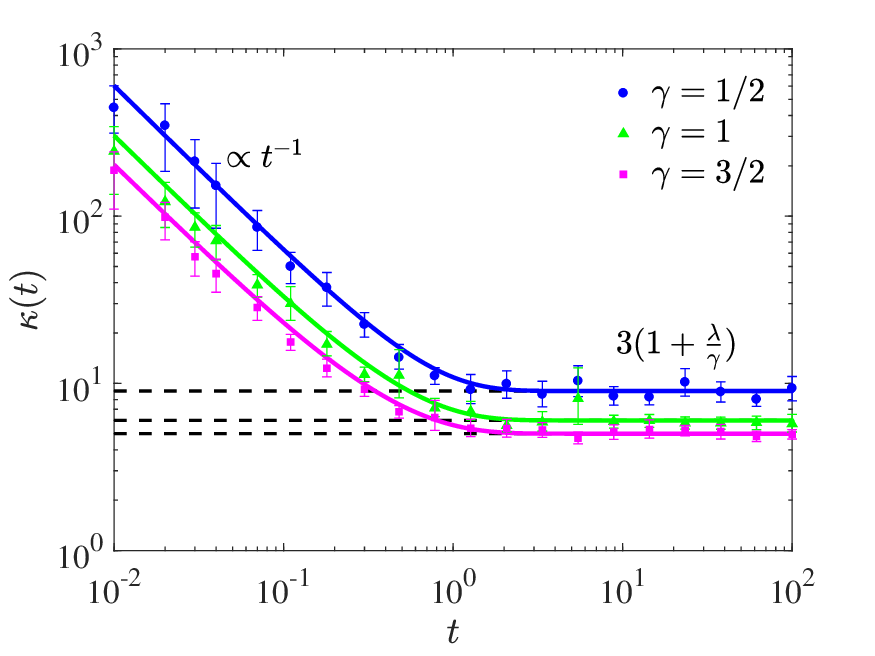}
\put(1,70){\textbf{(c)}}
\end{overpic}
\caption{\textcolor{blue}{LM under an external harmonic potential, described by Eq.~\eqref{LM-external} for $x_0=0$ and
$\gamma=1/2,1,3/2$. Coloured curves and symbols show theory and
simulations, respectively. (a) Stationary PDFs in Eq.~\eqref{eq-external-pdf}. The black solid curve shows the internal
stationary Gaussian PDF in Eq.~\eqref{st-pdf-LM-internal}, and the dashed
curves show the external far-tail approximations
 in Eq.~\eqref{st-pdf-LM-external}. The symbols show the simulated PDFs
at $t=99.9$. (b) MSD \eqref{MSD-LM-ex}.
(c) Kurtosis \eqref{OU_LM_kurtosis}. Dashed lines in panels (b) and (c)
mark stationary values. For each $\gamma$, the estimates use
$5\times10^4$ trajectories in (a) and $10^4$ in (b) and (c), with
$dt=0.01$ and $d\tau=0.001$.
Here $\lambda=\eta=1$, $D_1=1/2$, and $T=100$.}}
\label{figure2}
\end{figure}

Although the inverse Fourier transform in Eq.~\eqref{eq-external-pdf} is
originally defined on the real $k$-axis,  its \textcolor{blue}{exact integral representation and}  far-tail behaviour can be
analysed by continuing the characteristic function into the
complex $k$-plane and deforming the Fourier contour, as in the standard
asymptotic analysis of Fourier-type integrals
\cite{miller2006,bleisteinHandelsman1986,benderOrszag1999}. Following the detailed derivation in Appendix~\ref{app-d}, \textcolor{blue}{the exact integral representation for $x>0$ is shown in Eq.~\eqref{eq-st-real-integral}, and} the asymptotic PDF of the LM-driven OU process takes on the form
\begin{eqnarray}
{\color{blue}
P_{\rm st}^{\rm tail}(x)\sim\frac{\gamma}{\lambda}\sqrt{\frac{D_1}{\eta}}\exp\left(\frac{\gamma
\pi^2}{12\lambda}\right)\frac{\exp\left(-\sqrt{\frac{\eta}{D_1}}|x|\right)}{|x|^2},}
\label{st-pdf-LM-external}
\end{eqnarray}
for $|x|\to\infty$, which exhibits an exponential far tail with prefactor
$|x|^{-2}$. In particular, the stationary far-tail behaviour is independent
of the initial position $x_0$. Figure \ref{figure2}(a) illustrates this
non-Gaussian stationary PDF. In contrast to  the internal construction,
where the stationary state is Gaussian ~\eqref{st-pdf-LM-internal}, the
stationary PDF in the external construction retains the influence of the
gamma subordinator.

\begin{figure}
\centering
\includegraphics[width=0.9\linewidth]
{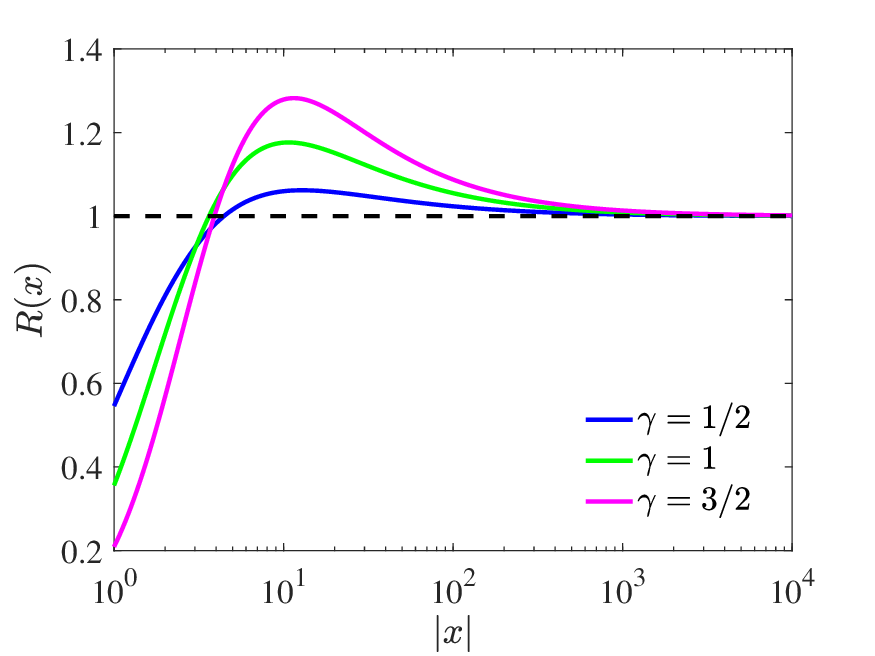}
\caption{\textcolor{blue}{Ratio $R(x)$ of the stationary PDF to its leading far-tail approximation
for different values of the gamma distribution parameter $\gamma$ \eqref{pdf-gamma}. The curves
are obtained by numerical evaluation of the integral in Eq.~\eqref{eq-tail-ratio}. The horizontal
dashed line marks $R=1$. Here $\lambda=\eta=1$ and $D_1=1/2$.}}
\label{fig-ratio}
\end{figure}

\textcolor{blue}{
To quantify the convergence to the far-tail expression \eqref{st-pdf-LM-external}, we introduce the
dimensionless ratio $R(x)=P_{\rm st}(|x|)/P_{\rm st}^{\rm tail}(x)$ of the stationary PDF
\eqref{eq-st-real-integral} with $\beta=\sqrt{\eta/D_1}$ to its leading asymptotic approximation
\eqref{st-pdf-LM-external}. This ratio has the expression
\begin{eqnarray}
\nonumber
R(x)&=&\frac{\lambda\sqrt{\eta/D_1} |x|^2}{\pi\gamma}\exp\left(-\frac{\gamma\pi^2}{12\lambda}\right)
\int_0^\infty e^{-r|x|}\\
\nonumber
&&\times\exp\left[\frac{\gamma}{2\lambda}\operatorname{Re}\operatorname{Li}_2\left(\left(1+\frac{r}{
\sqrt{\eta/D_1}}\right)^2\right)\right]\\
&&\times\sin\left[\frac{\gamma\pi}{\lambda}\ln\left(1+\frac{r}{\sqrt{\eta/D_1}}\right)\right]dr,
\label{eq-tail-ratio}
\end{eqnarray}
where $x\ne0$.}
Figure~\ref{fig-ratio} illustrates the convergence $R(x)\to1$ as $|x|\to\infty$. This convergence
is slower for larger values of $\gamma$. For the parameter sets considered in Fig.~\ref{fig-ratio},
the deviation of $R(x)$ from unity is below $5\%$ in the numerically investigated range $250\leq |x|
\leq 10^4$.

\subsection{MSD and TAMSD}

The moments and central moments of the externally confined LM can be
obtained directly from the logarithm of the characteristic function
\eqref{characteristic-function-LM-external}. Using the
small-argument expansion \cite{maximon2003,lewin1981}
\begin{eqnarray}
\operatorname{Li}_2(-z)
=
-z+\frac{z^2}{4}
+O(z^3),
\qquad z\to0,
\label{dilogarithm-small-y}
\end{eqnarray}
we obtain
\begin{eqnarray}
\ln\widehat{P}(k,t|x_0)
&=&
ikx_0e^{-\lambda t}
-
\frac{\gamma D_1}{2\eta\lambda}
\left(
1-e^{-2\lambda t}
\right)k^2
\nonumber\\
&&+
\frac{\gamma D_1^2}{8\eta^2\lambda}
\left(
1-e^{-4\lambda t}
\right)k^4
+
O(k^6).
\label{external-log-characteristic-expansion}
\end{eqnarray}
Using formula (26.1.12) in \cite{abramowitz1964}, the logarithm of the characteristic function has the cumulant expansion
\begin{eqnarray}
\ln\widehat{P}(k,t|x_0)
&=&
ik\langle x(t)\rangle
-\frac{k^2}{2}\mu_2(t)\nonumber\\
&&-\frac{ik^3}{6}\mu_3(t)
+\frac{k^4}{24}
\left[\mu_4(t)-3\mu_2^2(t)\right]
+O(k^5).\nonumber\\
\label{external-central-moment-expansion}
\end{eqnarray}
where $\mu_2(t)$ and $\mu_4(t)$ denote the second and fourth central moments respectively. 
% \begin{eqnarray}
% \mu_2(t)
% =
% \left\langle
% \left[
% x(t)-\left\langle x(t)\right\rangle
% \right]^2
% \right\rangle
% \end{eqnarray}
% and
% \begin{eqnarray}
% \mu_4(t)
% =
% \left\langle
% \left[
% x(t)-\left\langle x(t)\right\rangle
% \right]^4
% \right\rangle .
% \end{eqnarray}
Comparing Eqs.~\eqref{external-log-characteristic-expansion} and
\eqref{external-central-moment-expansion}, the first moment is
\begin{eqnarray}
\left\langle x(t)\right\rangle
=
x_0e^{-\lambda t},
\label{mean-LM-ex}
\end{eqnarray} and the second central moment is
\begin{eqnarray}
\mu_2(t)
=
\frac{\gamma D_1}{\eta\lambda}
\left(
1-e^{-2\lambda t}
\right).
\label{variance-LM-ex}
\end{eqnarray}
The second moment is therefore given by
\begin{eqnarray}
\left\langle x^2(t)\right\rangle
&=&
\left\langle x(t)\right\rangle^2+\mu_2(t)
\nonumber\\
&=&
x_0^2e^{-2\lambda t}
+
\frac{\gamma D_1}{\eta\lambda}
\left(
1-e^{-2\lambda t}
\right)\nonumber\\
&=& 
\left<x^2\right>_{\mathrm{st}}+\left(x_0^2-\left<x^2\right>_{\mathrm{st}}\right)e^{-2\lambda t},
\label{second-moment-LM-ex}
\end{eqnarray} where we introduce the stationary value \begin{eqnarray}\label{eq-st-value2}
\left<x^2\right>_{\mathrm{st}}=\frac{\gamma D_1}{\eta\lambda},
\end{eqnarray}reached for $t\to\infty$.

The MSD relative to the initial position $x_0$ can be obtained as
\begin{eqnarray}
\left\langle
\left[
x(t)-x_0
\right]^2
\right\rangle
&=&
\mu_2(t)
+
\left[
\left\langle x(t)\right\rangle-x_0
\right]^2
\nonumber\\
&=& \frac{\gamma D_1}{\eta\lambda}
\left(
1-e^{-2\lambda t}
\right)
+
x_0^2
\left(
1-e^{-\lambda t}
\right)^2.\nonumber\\
\label{MSD-LM-ex}
\end{eqnarray} 
In the short-time limit \(t\to0\), Eq.~(\ref{MSD-LM-ex}) reduces to
\begin{eqnarray}\label{MSD-external-short}
\left\langle
[x(t)-x_0]^2
\right\rangle
&\sim&
\frac{2\gamma D_1}{\eta}t,
\end{eqnarray}
which coincides with the MSD (\ref{msd-LM-x0}) of free LM. \textcolor{blue}{For $x_0=0$, Eqs.~\eqref{MSD-internal-short}
and~\eqref{MSD-external-short} show that both MSDs grow linearly
at short times. For $\lambda/\eta\ll1$, they grow at nearly the
same rate. At larger values of $\lambda/\eta$, the MSD grows more
slowly under internal confinement than under external confinement.}

In the long-time limit $t\to\infty$, the MSD is
\begin{eqnarray} \label{msd-st-2}
\left\langle
[x(t)-x_0]^2
\right\rangle
\sim
x_0^2
+
\left<x^2\right>_{\mathrm{st}},
\end{eqnarray} where the stationary value $\left<x^2\right>_{\mathrm{st}}$ is given in Eq.~(\ref{eq-st-value2}).
We note that, as in the internal-force formulation, the stationary MSD of LM under an external harmonic potential, given by Eq.~\eqref{msd-st-2}, retains an explicit dependence on the initial condition. More importantly, it also depends on the gamma subordinator
parameters $\gamma$ and $\eta$, as shown in
Fig.~\ref{figure2}(b). This is in contrast to the internal case (\ref{internal-msd-stationary}), where the stationary MSD is
independent of these parameters.  The results displayed in
Fig.~\ref{figure2}(b) correspond to the initial condition $x_0=0$,
for which the second moment and the MSD coincide.

{\color{blue}We next calculate the TAMSD. From Eq.~\eqref{solution-LM-external},  we have
\begin{eqnarray}
x(t+\Delta)
=e^{-\lambda\Delta}
{x(t)}
+\int_t^{t+\Delta}e^{-\lambda(t+\Delta-s)}dL(s). 
\end{eqnarray}
Since the increments of $L(t)$ are independent and have zero mean,we have then we obtain the two-point correlation 
\begin{eqnarray}\label{app-correlation-external}
 \langle x(t+\Delta)x(t)\rangle
=e^{-\lambda\Delta}\langle x^2(t)\rangle.   
\end{eqnarray}
The MSI then follows from Eqs.~\eqref{second-moment-LM-ex} and~\eqref{app-correlation-external},
\begin{eqnarray}
\nonumber
\left\langle [x(t+\Delta)-x(t)]^2\right\rangle
&=&\left(x_0^2-\frac{\gamma D_1}{\eta\lambda}\right)
e^{-2\lambda t}\left(1-e^{-\lambda\Delta}\right)^2\\
&&+\frac{2\gamma D_1}{\eta\lambda}
\left(1-e^{-\lambda\Delta}\right).
\label{external-msi}
\end{eqnarray}
Taking $t\to\infty$, one gets the stationary MSI  \begin{eqnarray}\label{st-external-msi}
\lim_{t\to\infty}
\left\langle [x(t+\Delta)-x(t)]^2 \right\rangle
= \frac{2\gamma D_1}{\eta\lambda}
\left(1-e^{-\lambda\Delta}\right).
\end{eqnarray}
Then the mean TAMSD is 
\begin{eqnarray}
\nonumber
\left\langle\overline{\delta^2(\Delta)}\right\rangle
&=&\frac{2\gamma D_1}{\eta\lambda}(1-e^{-\lambda\Delta})\notag+\left(x_0^2-\frac{\gamma D_1}{\eta\lambda}\right)
(1-e^{-\lambda\Delta})^2\\
&&\times
\frac{1-e^{-2\lambda(T-\Delta)}}{2\lambda(T-\Delta)} .
\label{app-tamsd-external-exact}
\end{eqnarray}

Thus, the short-lag ($\Delta\to0$) behaviour is
\begin{equation}
\left\langle\overline{\delta^2(\Delta)}\right\rangle
\sim\frac{2\gamma D_1}{\eta}\Delta .
\label{app-tamsd-external-short}
\end{equation}
which is independent of  $x_0$ and $T$.

\begin{figure}
\centering
\includegraphics[width=0.9\linewidth]{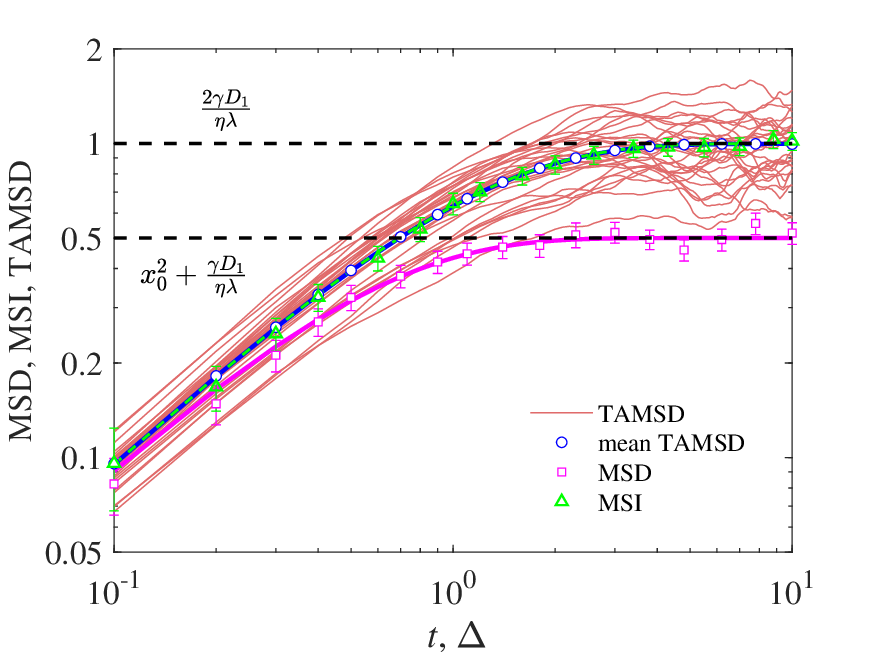}
\caption{\textcolor{blue}{MSD, MSI and TAMSD of LM under an
\textit{external} harmonic potential. Magenta squares show the ensemble
MSD at time $t$, green triangles show the MSI at lag $\Delta$ for  starting time $t=10$, and blue circles show the mean TAMSD at
lag $\Delta$. The curves of the same colours show the corresponding
analytical results from Eqs.~\eqref{MSD-LM-ex}, ~\eqref{external-msi}
and~\eqref{app-tamsd-external-exact}, respectively.
The simulations are obtained from $3000$ independent trajectories of
measurement time $T=100$. The thin red curves show the
TAMSDs of $30$ individual trajectories as functions of the
lag time $\Delta$.  The parameters are
$x_0=0$, $\lambda=\gamma=\eta=1$, and $D_1=1/2$. }}
\label{fig-tamsd-external}
\end{figure}

For $T\to\infty$, Eq.~\eqref{app-tamsd-external-exact}
reduces to
\begin{equation}
\lim_{T\to\infty}\left\langle\overline{\delta^2(\Delta)}\right\rangle
=\frac{2\gamma D_1}{\eta\lambda}(1-e^{-\lambda\Delta}),
\label{app-tamsd-external-long-record}
\end{equation}
which coincides with the stationary MSI in Eq.~\eqref{st-external-msi}. The plateau $2\gamma D_1/
(\eta\lambda)$ is approached for $\Delta\gg\lambda^{-1}$. The plateau is twice the stationary
second moment \eqref{eq-st-value2}. When $\gamma=\eta$, it coincides with the internal case
\eqref{app-tamsd-internal-long-record}, and the internal process approaches the common
plateau more slowly since $\eta\ln(1+\lambda/\eta)<\lambda$, as shown in
Figs.~\ref{fig-tamsd-internal} and \ref{fig-tamsd-external}.}

\subsection{Higher-order statistics}

Comparing Eqs.~(\ref{external-log-characteristic-expansion}) and (\ref{external-central-moment-expansion}), we note that the expansion of \textcolor{blue}{the logarithm} of the characteristic function contains no cubic term in $k$. It therefore
follows immediately that the third central moment vanishes,
\begin{equation}
\mu_3(t)=\left\langle
[x(t)-\langle x(t)\rangle]^3
\right\rangle
=0.
\end{equation}
Thus the skewness satisfies
\begin{equation}
s(t)=
\frac{\mu_3(t)}{\mu_2^{3/2}(t)}=0
\end{equation}
\textcolor{blue}{for $t>0$. The symmetry of the PDF follows
directly from Eq.~\eqref{characteristic-function-LM-external}.
After removing the factor $\exp(ikx_0e^{-\lambda t})$, the
characteristic function of the centred position
$x(t)-x_0e^{-\lambda t}$ is real and even in $k$. Thus, the position
PDF is symmetric about its mean $\langle x(t)\rangle=x_0e^{-\lambda t}$.}

Comparison of the fourth-order terms in
Eqs.~\eqref{external-log-characteristic-expansion} and
\eqref{external-central-moment-expansion} gives
\begin{eqnarray}
\mu_4(t)-3\mu_2^2(t)
=
\frac{3\gamma D_1^2}{\eta^2\lambda}
\left(
1-e^{-4\lambda t}
\right).
\end{eqnarray}
Using Eq.~\eqref{variance-LM-ex}, the fourth central moment is therefore
\begin{eqnarray}
\mu_4(t)
&=&
3
\left[
\frac{\gamma D_1}{\eta\lambda}
\left(
1-e^{-2\lambda t}
\right)
\right]^2+
\frac{3\gamma D_1^2}{\eta^2\lambda}
\left(
1-e^{-4\lambda t}
\right),\nonumber\\
\label{OU_LM_central_fourth_moment}
\end{eqnarray} and
the kurtosis reads
\begin{eqnarray}
\kappa(t)
&=&
\frac{\mu_4(t)}{\mu_2^2(t)}
=
3
+
\frac{3\lambda}{\gamma}
\frac{
1-e^{-4\lambda t}
}{
\left(
1-e^{-2\lambda t}
\right)^2
}
\nonumber\\
&=&
3+\frac{3\lambda}{\gamma}\coth(\lambda t).
\label{OU_LM_kurtosis}
\end{eqnarray}
It is worth noting that 
the second central moment, fourth central moment, and kurtosis are all independent of
$x_0$, in contrast to the internal harmonic case. The kurtosis is also independent of $D_1$ and
$\eta$. Figure \ref{figure2}(c) shows the temporal evolution of the kurtosis.
In the short-time limit $t\to0$, one has
$
\coth(\lambda t)
\sim
1/(\lambda t)
+
\lambda t/{3}
$
and it follows that
\begin{eqnarray}
\kappa(t)
&\sim&
3+\frac{3}{\gamma t}.
\label{OU_LM_kurtosis-short}
\end{eqnarray}
Thus, the short-time kurtosis coincides to leading order with that of
the free LM in Eq.~\eqref{kurtosis-LM-x0}. \textcolor{blue}{
Under internal confinement, the kurtosis also scales as $t^{-1}$,
with a generally different prefactor. For $x_0=0$, this prefactor
approaches $3/\gamma$ as $\lambda/\eta\to0$, see Eq.~\eqref{in_LM_kurtosis-short}.} In the regime 
$t\ll\lambda^{-1}$, the external harmonic force has not yet
significantly modified the stochastic fluctuations. In the long-time limit $t\to\infty$, one has
$
\coth(\lambda t)
\sim
1
+
2e^{-2\lambda t},
$
and consequently, the kurtosis approaches the non-Gaussian stationary value
\begin{eqnarray}
\kappa(t)
\sim
3+\frac{3\lambda}{\gamma}.
\label{OU_LM_stationary-kurtosis}
\end{eqnarray}
Despite the external harmonic confinement, the stationary state
remains non-Gaussian, consistently with the exponential far-tail
behaviour of the stationary PDF in
Eq.~\eqref{pdf-LM-ex_stationary-tail}. Moreover,  the asymptotic relaxation rate of the kurtosis is $2\lambda$,
which is determined solely by the external harmonic confinement.
This contrasts with the internal construction, where the relaxation
factors depend jointly on the harmonic confinement and the gamma
subordinator.  \textcolor{blue}{Comparison with the internal result~\eqref{internal-kurtosis-stationary}
shows that the external stationary kurtosis exceeds the internal value
by $3\lambda/\gamma$, so the difference decreases as $\gamma$ increases.}

\section{Discussion and conclusions}\label{section5}

In this work, we studied LM under the influence of harmonic confinement and compared two distinct ways of introducing the confinement through a harmonic potential. In the internal construction, the harmonic force acts on the parent process in the operational time before subordination. In the external construction, the harmonic force acts directly in the physical time on the LM-driven process. Although these two
constructions have been studied separately in previous works
\cite{sabino2020,gajda2023}, we here derive additional quantities as well as place them in a unified physical framework
and show that these two constructions are generally inequivalent. In particular, they lead to
different transient relaxation laws, stationary PDFs, MSDs, and higher-order
statistics. These results are also relevant for the general formulation of subordination schemes in external potentials. \textcolor{blue}{Table~\ref{table-known-new} compares the results of
previous studies with the contributions of the present work.}

\begin{table*}[t]
\color{blue}
\caption{\textcolor{blue}{
Comparison of previous studies with the present analysis, highlighting the new contributions of this work for the LM under internal and external harmonic potentials.}
}
\label{table-known-new}
\centering
\small
\setlength{\tabcolsep}{4pt}
\renewcommand{\arraystretch}{1.15}
\begin{ruledtabular}
\begin{tabular}{
>{\raggedright\arraybackslash}p{0.10\textwidth}
>{\raggedright\arraybackslash}p{0.15\textwidth}
>{\raggedright\arraybackslash}p{0.32\textwidth}
>{\raggedright\arraybackslash}p{0.35\textwidth}
}
Construction
& Quantity\par or equation
& Previous results
& Present analysis
\\
\hline

Internal
& PDF 
& Hermite spectral
representation and
stationary Gaussian PDF~\cite{li2014}
& convergence properties and \newline short- and long-time limits
\\[5pt]
\cline{2-4}

& Moments
& mean and autocovariance~\cite{poczynek2020}
& 
MSD and its short-  and long-time limits
\newline MSI and its stationary limit
\\[5pt]
\cline{2-4}

& TAMSD
& 
& mean TAMSD and \newline
long-time limit
\\[5pt]
\cline{2-4}

& Kurtosis
& 
& explicit kurtosis \newline
\\
\hline

External
& PDF 
& 
characteristic functions~\cite{sabino2020}
& stationary PDF analysis and far-tail asymptotics
\\[5pt]
\cline{2-4}

& Moments
& mean and variance~\cite{sabino2020}
& 
MSD and its short-   and long-time limits
\newline MSI and its stationary limit
\\[5pt]
\cline{2-4}

& TAMSD
& 
& mean TAMSD and \newline
long-time limit
\\[5pt]
\cline{2-4}

& Kurtosis
& explicit kurtosis~\cite{sabino2020}
& 
asymptotic analysis and comparison \newline with internal confinement
\\
\hline

Both
& Fokker-Planck\par equation
& 
generator of free LM~\cite{colantoni2023}.
& comparison of the two operators \newline and their inequivalence
\\

\end{tabular}
\end{ruledtabular}
\end{table*}

For the internal harmonic potential, the PDF is expressed as a subordinated mixture of OU
transition densities. The random time change produces non-Gaussian transient PDFs. However,
in the long-time limit, the parent OU process reaches its Gaussian equilibrium state in the
operational time. Since this equilibrium PDF is independent of the operational time, the
subsequent random time change no longer modifies the stationary PDF. Therefore, the internal
harmonic potential leads to a Gaussian stationary PDF. For the external harmonic potential,
the situation is qualitatively different. Here, the harmonic force acts continuously in
physical time, while the fluctuations are generated by LM noise. As a result, the external
harmonic potential preserves the non-Gaussian features of LM even in the stationary state,
where the stationary PDF exhibits exponential far tails.  We also derived the MSD and
kurtosis for both constructions. The internal and external models exhibit distinct transient
relaxation laws. In the internal case, the relaxation is governed jointly by the subordination
kernel and the harmonic force, whereas in the external case it is governed solely by the
harmonic force. {\color{blue} Similar to the OU process, both confined processes are ergodic
in the stationary state. The TAMSD of a single trajectory approaches the ensemble MSI as the
measurement time increases. At lags much longer than the correlation time, the two positions
are effectively uncorrelated, and the mean TAMSD approaches twice the stationary variance.}

\textcolor{blue}{We specifically point out} that the role of the initial position differs
fundamentally between the internal and external constructions. For the internally confined LM,
the formal solution is \cite{poczynek2020}
\begin{equation}
x(t)=x_0 e^{-\lambda\tau(t)}+\int_0^{\tau(t)}e^{-\lambda[\tau(t)-\tau']}\xi(\tau')\,d\tau'.
\end{equation}
Since the operational time $\tau(t)$ is random, the initial-condition contribution $x_0e^{-
\lambda\tau(t)}$ is itself random. It therefore cannot be removed as a deterministic spatial
shift. Consequently, for a general initial position $x_0$, the central moments and kurtosis
of the internally confined process generally depend on $x_0$, as noted in the discussion
following Eq.~(\ref{eq-kur}). By contrast, the externally confined LM has the exact solution
\begin{equation}
x(t)=x_0 e^{-\lambda t}+\int_0^te^{-\lambda(t-s)}\,dL(s).
\end{equation}
Here, the initial-condition contribution $x_0e^{-\lambda t}$ is deterministic and it merely
shifts the PDF. Therefore, although the noncentral moments of the externally confined process
depend on $x_0$, its central moments and kurtosis are independent of the initial position.
\textcolor{blue}{Under external confinement, the kurtosis \eqref{OU_LM_kurtosis} decreases from
asymptotic behaviour $1/ t$ to a plateau above the Gaussian value.} In both cases, the stationary
PDF becomes independent of $x_0$, whereas the stationary MSD measured relative to the initial
position retains an additive contribution $x_0^2$. \textcolor{blue}{The stationary kurtosis thus
distinguishes the two models even when their stationary MSDs coincide. A complementary test is
to measure the transient kurtosis at different initial distances $|x_0|$ from the trap centre.
Only under internal confinement does the transient kurtosis depend on this distance.
Table~\ref{table2} summarises the stationary PDFs and the limiting behaviour of the MSD, the
MSI, mean TAMSD, and kurtosis for both constructions.}

\begin{table*}[t]
\color{blue}
\caption{\textcolor{blue}{Summary of the stationary PDFs, the short- and long-time
behaviours of the MSD and kurtosis, the stationary MSI, and the short- and
long-lag behaviours of the mean TAMSD for the two
confinement constructions.
The symbol $\sim$ denotes asymptotic equivalence,
while $\simeq$ indicates the asymptotic scaling
without specifying the prefactor.
The large-lag plateaus are obtained by taking
$T\to\infty$ before $\Delta\to\infty$.
Both stationary PDFs are independent of $x_0$.}}
\label{table2}
\centering
\small
\setlength{\tabcolsep}{0pt}
\renewcommand{\arraystretch}{1.10}
% Use fixed-width cells and join the short- and long-time rows in column 1.
% Only the colour and amsmath packages already loaded by the manuscript are used.
\newcommand{\lmcell}[2]{\hspace*{2pt}%
  \parbox[c]{\dimexpr#1\textwidth-4pt\relax}{%
    \centering\vspace*{0.8pt}\strut#2\strut\par\vspace*{0.8pt}}%
  \hspace*{2pt}}
\newcommand{\lmquantity}[1]{\lmcell{0.20}{#1}}
\newcommand{\lmtime}[1]{\lmcell{0.14}{#1}}
\newcommand{\lmlaw}[2]{\lmcell{0.33}{#1\par #2}}
\newcommand{\lmband}[3]{\multicolumn{4}{@{}l@{}}{%
  \setlength{\fboxsep}{0pt}%
  \colorbox[gray]{1.00}{%
    \makebox[0.34\textwidth][l]{\hspace*{2pt}\strut\textbf{#1}}%
    \makebox[0.33\textwidth][c]{\strut#2}%
    \makebox[0.33\textwidth][c]{\strut#3}}}}
\newcommand{\lmregimes}[1]{\multicolumn{3}{@{}c@{}}{%
  \begin{tabular}{@{}ccc@{}}#1\end{tabular}}}
\begin{tabular}{@{}cccc@{}}
\hline
\lmquantity{\textbf{Quantity}} & \lmtime{\textbf{Time regime}}
& \lmcell{0.33}{\textbf{Internal confinement}}
& \lmcell{0.33}{\textbf{External confinement}} \\
\hline
\lmband{PDF}
  {Eq.~\eqref{pdf-LM-internal-final}}
  {Eq.~\eqref{pdf-LM-external-time}} \\
\lmquantity{$P(x,t\mid x_0)$}
& \lmtime{long}
& \lmlaw{Eq.~\eqref{st-pdf-LM-internal}}
        {Gaussian\\ $P_{\rm st}(x)=\sqrt{\lambda/(2\pi D_1)}\,e^{-\lambda x^2/(2D_1)}$}
& \lmlaw{Eq.~\eqref{st-pdf-LM-external}}
        {Non-Gaussian, with far tails\\ $\simeq |x|^{-2}e^{-|x|\sqrt{\eta/D_1}}$} \\
\hline
\lmband{MSD}{Eq.~\eqref{MSD-internal-LM}}{Eq.~\eqref{MSD-LM-ex}} \\
\lmquantity{$\langle[x(t)-x_0]^2\rangle$}
& \lmregimes{
  \lmtime{short}
  & \lmlaw{Eq.~\eqref{MSD-internal-short}\textsuperscript{*}}{$\simeq t$}
  & \lmlaw{Eq.~\eqref{MSD-external-short}}{$\sim (2\gamma D_1/\eta)t$} \\
  \hline
  \lmtime{long}
  & \lmlaw{Eq.~\eqref{internal-msd-stationary}}
          {$\sim x_0^2+D_1/\lambda$}
  & \lmlaw{Eq.~\eqref{msd-st-2}}
          {$\sim x_0^2+\gamma D_1/(\eta\lambda)$}
} \\
\hline

\lmband{MSI}
  {Eq.~\eqref{internal-msi}}
  {Eq.~\eqref{external-msi}} \\
\lmquantity{$\langle[x(t+\Delta)-x(t)]^2\rangle$}
& \lmtime{long}
& \lmlaw{Eq.~\eqref{st-internal-msi}}
        {$\sim \dfrac{2D_1}{\lambda}
         \left[1-\left(1+\frac{\lambda}{\eta}\right)^{-\gamma\Delta}\right]$}
& \lmlaw{Eq.~\eqref{st-external-msi}}
        {$\sim \dfrac{2\gamma D_1}{\eta\lambda}
         \left(1-e^{-\lambda\Delta}\right)$} \\
\hline

\lmband{Mean TAMSD}
  {Eq.~\eqref{app-tamsd-internal-exact}}
  {Eq.~\eqref{app-tamsd-external-exact}} \\
\lmquantity{$\langle\overline{\delta^2(\Delta)}\rangle$}
& \lmregimes{
  \lmtime{short lag}
  & \lmlaw{Eq.~\eqref{app-tamsd-internal-short}\textsuperscript{*}}
          {$\simeq \Delta$}
  & \lmlaw{Eq.~\eqref{app-tamsd-external-short}}
          {$\sim (2\gamma D_1/\eta)\Delta$} \\
  \hline
  \lmtime{long lag}
  & \lmlaw{Eq.~\eqref{app-tamsd-internal-long-record}}
          {$\sim 2D_1/\lambda$}
  & \lmlaw{Eq.~\eqref{app-tamsd-external-long-record}}
          {$\sim 2\gamma D_1/(\eta\lambda)$}
} \\
\hline

\lmband{Kurtosis}
  {Eq.~\eqref{eq-kur}}
  {Eq.~\eqref{OU_LM_kurtosis}} \\
\lmquantity{$\kappa(t)$}
& \lmregimes{
  \lmtime{short}
  & \lmlaw{Eq.~\eqref{internal-kurtosis-short-general}\textsuperscript{*}}{$\simeq t^{-1}$}
  & \lmlaw{Eq.~\eqref{OU_LM_kurtosis-short}}
          {$\sim 3/(\gamma t)+3$} \\
  \hline
  \lmtime{long}
  & \lmlaw{Eq.~\eqref{internal-kurtosis-stationary}}{$\sim 3$}
  & \lmlaw{Eq.~\eqref{OU_LM_stationary-kurtosis}}{$\sim 3+3\lambda/\gamma$}
} \\
\hline
\end{tabular}
\par\smallskip
\begin{minipage}{\textwidth}
\small\raggedright
\textsuperscript{*}\,The coefficients depend on the initial position $x_0$. For the mean TAMSD,
the coefficient also depends on the measurement time $T$.
\end{minipage}
\end{table*}

The inequivalence between the internal and external constructions can also be studied at the level of the Fokker-Planck equation (see the detailed discussion in Appendix~\ref{app-c})
\begin{eqnarray}
\frac{\partial}{\partial t}P(x,t)={\cal G} P(x,t),
\end{eqnarray}
where ${\cal G}$ is the forward Fokker-Planck operator. In the internal construction, the gamma subordination acts on the complete OU forward operator,
\begin{eqnarray}
{\cal G}_{\rm int}
=-\gamma
\ln\Bigg(
1-\frac{1}{\eta}
\left(
\lambda \frac{\partial}{\partial x}\left(x\,\cdot\right)
+
D_1\frac{\partial^2}{\partial x^2}
\right)
\Bigg),
\end{eqnarray}
where the operator logarithm is defined through the
spectral decomposition of the OU operator, see the detailed definition in Appendix~\ref{app-c}.
In the external construction, the operator is instead the sum of the
physical time harmonic drift and the LM-noise generator,
\begin{eqnarray}
	{\cal G}_{\rm ext}
	=
	\lambda \frac{\partial}{\partial x}\left(x\,\cdot\right)
	-
	\gamma
	\ln\left(
	1-\frac{D_1}{\eta}\frac{\partial^2}{\partial x^2}
	\right).
\end{eqnarray}
These two operators are generally not identical and provide an explanation
of the different stationary PDFs obtained in the two constructions.

By their definitions, the internal and external harmonic-force implementations
correspond to distinct physical scenarios. In the internal construction,
both the stochastic motion and the restoring force evolve in operational
time. \textcolor{blue}{When the gamma clock registers only a small increment
during an interval of physical time, the particle typically remains close to
its earlier position, and its conditional mean position shifts only slightly
toward the trap centre, see Eq.~\eqref{pdf-OU}.} \textcolor{blue}{To illustrate
internal confinement, consider a conventional CTRW in a
harmonic field. The particle jumps between sites and stays at each site until
its next jump. If the particle is away from the trap centre, the field favours
jumps toward the centre \cite{metzler2000generalized,bouchaud1990,scher1975}.
In the external construction, the restoring force acts continuously in
physical time, while the gamma clock acts only on the noise.  For example,
consider a bead held in an optical trap and subjected to occasional random
kicks. Between kicks, the trap continues to pull a displaced bead toward
the centre. An elastic cage can act in the same way if its restoring force
persists between kicks.}

\textcolor{blue}{This distinction can also be understood in terms of the
Einstein relation. Suppose that the parent OU process satisfies $D_1=\mu
k_{\rm B}T_{\rm bath}$, where $\mu$ is the particle mobility and $T_{\rm bath}$
is the temperature. Under internal confinement, the same gamma clock acts on
both diffusion and the restoring drift, preserving the Gaussian equilibrium
PDF of the parent process, see Eq.~\eqref{st-pdf-LM-internal}. Under
external confinement, the effective diffusion coefficient of the free LM
driving process is $\gamma D_1/\eta$, as shown in Eq.~\eqref{msd-LM-x0},
while the restoring force acts in physical time with the same mobility
$\mu$. The Einstein relation at the same temperature holds only when
$\gamma=\eta$. In that case, the two constructions have the same stationary
variance, but the external stationary kurtosis is larger than three, as
shown in Eq.~\eqref{OU_LM_stationary-kurtosis}. Thus, satisfying the Einstein
relation at the level of second-order statistics does not necessarily imply
thermal equilibrium in the external construction.}

It is instructive to compare the present results with recent studies on DD
models under harmonic confinement. Lanoisel{\'e}e and coauthors studied a
DD model inside a harmonic potential and demonstrated that the stationary
behaviour depends on the physical origin of the diffusivity fluctuations
\cite{yann2022}: Temperature fluctuations may lead to a non-Gaussian stationary
PDF, while friction fluctuations can be formulated as a subordinated OU
process and yield a Gaussian stationary state. In fact, these two physical
origins of diffusivity fluctuations correspond, in the present framework,
to two different ways of introducing confinement internally or externally.
Carollo et al. studied a trapped Brownian particle with a diffusion coefficient
switching between two values and showed that harmonic confinement can
stabilise non-Gaussianity in the stationary state \cite{carollo2025}. Within
our framework, this model can be interpreted as an externally confined process
with a different random operational time $\tau(t)$. Their result is consistent
with our finding that, when the corresponding free DD or subordinated process
is non-Gaussian, external confinement may retain this non-Gaussianity
even in the stationary state. Because DD models of this type can also be
formulated within the subordination framework \cite{chechkin2017,dybiec2010},
our results show explicitly that whether the confining force acts before or
after the subordination mechanism is not merely a technical detail, but a
physically essential modelling choice.

Several directions remain open for future work. A natural extension is to
study Laplace motion in confined geometries with explicit boundaries. In
particular, reflecting boundaries would provide an alternative form
of confinement that is physically different from a harmonic potential
\cite{guggenberger2019,vojta2020} and it would be interesting to compare
whether the inequivalence between the internal and external constructions
persists in such bounded domains. Beyond harmonic confinement, it would also
be interesting to consider potentials that are either steeper or shallower
than harmonic \cite{guggenberger2021,guggenberger2022}.  The other important
direction concerns first passage problems. For absorbing boundaries, one may
ask how the gamma subordination and the order of applying the force affect the
survival probability, the first passage time PDF, and the mean first passage
time. These questions are especially relevant for transport in crowded or
heterogeneous environments \cite{waig2023,hofling2013,weiss2004,krapf2020},
where non-Gaussian fluctuations, intermittent dynamics, and dynamically
varying transport properties, such as stochastically changing anomalous
diffusion exponents \cite{sam2025}, may coexist with boundary interactions.

\begin{acknowledgments}
Y.L. acknowledges financial support from the National Natural Science
Foundation of China (Grant No. 12372382) and from the Basic Research Program
of Jiangsu (Grant No. BK20250187). R.M. acknowledges financial support from
the German Science Foundation (DFG Grants No. ME 1535/22-1 and No. 318763901,
CRC1294 Project B10) and NSF-BMBF CRCNS (Grant No. 2112862/STAXS).
\end{acknowledgments}

\section*{DATA AVAILABILITY}
The code and data used to generate the simulation results and figures are available at \cite{code}.

\appendix

\section{Stochastic simulations}\label{app-a}

We here provide the details to generate the sample trajectories of the LM under the influence external or internal harmonic potentials. We first describe the simulation procedure used to generate trajectories of free
LM, $L(t)=B[\tau(t)]$, defined in Eq.~\eqref{LM0}, at discrete physical
times $t_n=ndt$, where $dt=T/N$ is the time step and $T$ is the total
trajectory length. The simulations are  performed by generating two independent
trajectories: a gamma subordinator trajectory $\tau(t_n)$ in physical time and
a Brownian trajectory $B(\tau_k)$ in operational time. The operational-time
grid is defined by $\tau_k=kd\tau$, where $d\tau$ is the operational-time
step. In practice, $d\tau$ is chosen much smaller than $dt$, for example
$d\tau=dt/10$.

\textcolor{blue}{Following Refs.~\cite{liang2023clocks,wang2025},
we locate each clock value $\tau(t_n)$ between adjacent points on
the operational time grid by choosing $k$ such that}
\begin{eqnarray}\label{C1}
kd\tau \leq \tau(t_n) \leq (k+1)d\tau .
\end{eqnarray}
The free LM trajectory at time $t_n$ is obtained by
evaluating the Brownian trajectory at the nearest
operational-time grid point,
\textcolor{blue}{
\begin{equation}
L(t_n)=B(j_n d\tau), \quad
j_n=\left\lfloor \frac{\tau(t_n)}{d\tau}
+\frac{1}{2}\right\rfloor,
\label{C2}
\end{equation}
where $\lfloor\cdot\rfloor$ denotes the floor function.}
%\begin{eqnarray}\label{C2}
%L(t_n)=B(\tau_k)
%\quad \mathrm{or} \quad
%L(t_n)=B(\tau_{k+1}) .
%\end{eqnarray}
%The difference between these two choices becomes negligible when $d\tau$ is
%sufficiently small.

\textcolor{blue}{To use the same grid construction for both types
of confinement, we simulated the internal OU parent by an Euler
update on the operational time grid. At $t_n$ we used the value at
index $j_n$ defined in Eq.~\eqref{C2}.}
\textcolor{blue}{For an OU parent, its PDF in
Eq.~\eqref{pdf-OU} also gives a grid-free alternative. Let
$\Delta\tau_n=\tau(t_{n+1})-\tau(t_n)$ be an independent gamma
increment drawn from Eq.~\eqref{pdf-gamma} with $t=dt$.
Conditional on $\Delta\tau_n$, the exact update is
\begin{eqnarray}
x(t_{n+1})=
e^{-\lambda\Delta\tau_n}x(t_n)
+\sqrt{\frac{D_1}{\lambda}
       \left(1-e^{-2\lambda\Delta\tau_n}\right)}\,Z_n,\nonumber\\   
\end{eqnarray}
where the $Z_n$ are independent standard Gaussian variables,
independent of the gamma clock. This update samples the internally
confined process exactly at the observation times $t_n$ and
requires no operational-time grid.}

%For LM~\eqref{eqs-LM-internal} with an internal harmonic potential, the
%same subordination procedure is used, which is also described in \cite{magdziarz2007fractional}, but the Brownian parent process is
%replaced by the Ornstein-Uhlenbeck parent process $X(\tau)$. Thus, after
%locating the operational time $\tau(t_n)$, we assign
%\begin{eqnarray}
%x(t_n)=X(\tau_k)
%\quad \mathrm{or} \quad
%x(t_n)=X(\tau_{k+1}) .
%\end{eqnarray}
%Here $X(\tau_k)$ and $X(\tau_{k+1})$ denote the values of the
%Ornstein-Uhlenbeck process at the corresponding operational times, generated
%from Eq.~\eqref{eq-diffusivity}.

For LM~\eqref{LM-external} with an external harmonic potential, the free LM trajectory $L(t_n)$ is first
generated using Eqs.~\eqref{C1} and ~\eqref{C2}. The confined trajectory is then
obtained by discretising the Langevin equation in physical time as
\begin{eqnarray}
x(t_{n+1})
=
x(t_n)-\lambda x(t_n)dt
+
L(t_{n+1})-L(t_n).
\end{eqnarray}
For the simulations shown in Figs.~\ref{figure1} and \ref{figure2}, all trajectories are initialised at
the origin, \(x_0=0\).

\textcolor{blue}{To assess the discretisation error, we varied $dt$
and $d\tau$ separately at $t=0.01$ for $x_0=0$, $\lambda=\eta=1$,
and $\gamma=D_1=1/2$. We averaged the conditional second and fourth
moments of each discrete scheme over the gamma clock and used the
resulting moments to compute the MSD and kurtosis. For each observable
$Q$, we measured the relative error as
$|Q_{\rm grid}-Q_{\rm exact}|/|Q_{\rm exact}|$, where $Q_{\rm grid}$
is the value obtained from the discrete scheme and $Q_{\rm exact}$ is
the analytical value. At fixed
$d\tau=0.001$, halving $dt$ from $0.01$ to $0.005$ reduced the
relative error in the external MSD from $0.97\%$ to $0.47\%$.
At fixed $dt=0.01$, halving $d\tau$ from $0.001$ to $0.0005$
reduced the relative error in the kurtosis from $0.107\%$ to
$0.053\%$ under internal confinement and from $0.063\%$ to
$0.030\%$ under external confinement.}

\section{Calculation of moments from the Hermite expansion of the internal PDF}
\label{app-b}

We here show that the moments of the internally confined
LM can also be obtained directly from the Hermite expansion of the PDF
in Eq.~\eqref{pdf-LM-internal-final}. 

Using Eq.~\eqref{pdf-LM-internal-final} and introducing
\begin{equation}
\alpha=\frac{\lambda}{2D_1},
\qquad
u=\sqrt{\alpha}x,
\qquad
u_0=\sqrt{\alpha}x_0,
\end{equation}
the internally confined PDF can be written as
\begin{eqnarray}
P(x,t\mid x_0)
=
\sqrt{\frac{\alpha}{\pi}}
e^{-u^2}
\sum_{n=0}^{\infty}
\frac{H_n(u)H_n(u_0)}{2^n n!}
A_n(t).\nonumber\\
\end{eqnarray}
where $A_n(t)$ is defined in Eq.~\eqref{An-internal}.

The $q$th noncentral moment can then be written as
\begin{eqnarray}
\left\langle x^q(t)\right\rangle
&=&
\int_{-\infty}^{\infty}
x^qP(x,t\mid x_0)dx
\nonumber\\
&=&
\frac{\alpha^{-q/2}}{\sqrt{\pi}}
\sum_{n=0}^{\infty}
\frac{H_n(u_0)}{2^n n!}
A_n(t)
\int_{-\infty}^{\infty}
u^q e^{-u^2}H_n(u)du.\nonumber\\
\label{app-moment-general}
\end{eqnarray}
The required integrals are evaluated using the orthogonality relation
for the Hermite polynomials \cite{olver2010},
\begin{eqnarray}\label{Hermite-orthogonality-appendix}
\int_{-\infty}^{\infty}
e^{-u^2}H_n(u)H_m(u)du
=
\sqrt{\pi}2^n n!\delta_{nm},
\end{eqnarray}
where $\delta_{nm}$ is the Kronecker delta.

\subsection{First moment}

Using the Hermite-polynomial identity \cite{olver2010},
\begin{eqnarray}
u=\frac{1}{2}H_1(u),
\end{eqnarray}
we find that only
the mode $n=1$ contributes to the first moment. It follows that
\begin{eqnarray}
\left\langle x(t)\right\rangle
&=&
\alpha^{-1/2}
\frac{H_1(u_0)}{2}
A_1(t)
\nonumber\\
&=&
x_0A_1(t).
\end{eqnarray}
Substituting the explicit form of $A_1(t)$ yields
\begin{eqnarray}
\left\langle x(t)\right\rangle
=
x_0
\left(
1+\frac{\lambda}{\eta}
\right)^{-\gamma t},
\end{eqnarray}
in agreement with Eq.~\eqref{mean-internal-LM}.

\subsection{Second moment}

For the second moment, we use the Hermite-polynomial identity \cite{olver2010}
\begin{eqnarray}
u^2
=
\frac{1}{4}H_2(u)
+
\frac{1}{2}H_0(u).
\end{eqnarray}
Hence, only the modes $n=0$ and $n=2$ contribute, and we obtain
\begin{eqnarray}
\left\langle x^2(t)\right\rangle
&=&
\alpha^{-1}
\left[
\frac{1}{2}
+
\frac{H_2(u_0)}{4}A_2(t)
\right]\nonumber\\
&=&\frac{D_1}{\lambda}
+
\left(
x_0^2-\frac{D_1}{\lambda}
\right)
\left(
1+\frac{2\lambda}{\eta}
\right)^{-\gamma t}.
\end{eqnarray}
This result coincides with Eq.~\eqref{second-moment-internal-LM},
previously obtained by direct moment subordination.

\subsection{Third moment}

For the third moment, employing Hermite-polynomial identity \cite{olver2010}
\begin{eqnarray}
u^3
=
\frac{1}{8}H_3(u)
+
\frac{3}{4}H_1(u),
\end{eqnarray}
only the modes $n=1$ and $n=3$ contribute. Eq.
\eqref{app-moment-general} therefore gives
\begin{eqnarray}
\nonumber
\left\langle x^3(t)\right\rangle
=
\alpha^{-3/2}
\left[
\frac{3}{4}H_1(u_0)A_1(t)
+
\frac{1}{8}H_3(u_0)A_3(t)
\right].\\
\end{eqnarray}
Using
\begin{eqnarray}
H_1(u_0)=2u_0,
\quad
H_3(u_0)=8u_0^3-12u_0,
\end{eqnarray}
we find that
\begin{eqnarray}
\nonumber
\left\langle x^3(t)\right\rangle
&=&
3x_0\frac{D_1}{\lambda}A_1(t)
+
\left(
x_0^3
-
3x_0\frac{D_1}{\lambda}
\right)A_3(t)\nonumber\\
&=&
3x_0\frac{D_1}{\lambda}
\left(
1+\frac{\lambda}{\eta}
\right)^{-\gamma t}\nonumber\\
&&+
\left(
x_0^3
-
3x_0\frac{D_1}{\lambda}
\right)
\left(
1+\frac{3\lambda}{\eta}
\right)^{-\gamma t}.
\end{eqnarray}
This agrees with Eq.~\eqref{internal-third-moment}.

\subsection{Fourth moment}

For the fourth moment, we use \cite{olver2010}
\begin{eqnarray}
u^4
=
\frac{1}{16}H_4(u)
+
\frac{3}{4}H_2(u)
+
\frac{3}{4}H_0(u).
\end{eqnarray}
Only the modes $n=0$, $n=2$, and $n=4$ contribute. Substitution
into Eq.~\eqref{app-moment-general} gives
\begin{eqnarray}
\nonumber
\left\langle x^4(t)\right\rangle
=
\alpha^{-2}
\left[
\frac{3}{4}
+
\frac{3}{4}H_2(u_0)A_2(t)
+
\frac{1}{16}H_4(u_0)A_4(t)
\right].\\
\end{eqnarray}
Using
\begin{eqnarray}
H_2(u_0)=4u_0^2-2,\quad
H_4(u_0)
=
16u_0^4-48u_0^2+12,\nonumber\\
\end{eqnarray}
we obtain
\begin{eqnarray}
\left\langle x^4(t)\right\rangle
&=&
3\left(
\frac{D_1}{\lambda}
\right)^2
+
6\frac{D_1}{\lambda}
\left(
x_0^2-\frac{D_1}{\lambda}
\right)
\left(
1+\frac{2\lambda}{\eta}
\right)^{-\gamma t}
\nonumber\\
&&+
\left[
x_0^4
-
6x_0^2\frac{D_1}{\lambda}
+
3\left(
\frac{D_1}{\lambda}
\right)^2
\right]
\left(
1+\frac{4\lambda}{\eta}
\right)^{-\gamma t}.\nonumber\\
\end{eqnarray}
This is identical to the fourth moment obtained from the
moment-subordination relation in
Eq.~\eqref{internal-fourth-moment-general}.

\section{Derivation of the far-tail behaviour of the 
PDF in Eq.~\eqref{eq-external-pdf}}\label{app-d}

We here provide the 
detailed derivation of the far-tail behaviour of the PDF of the LM-driven OU process in Eq.~\eqref{eq-external-pdf} by continuing the characteristic function into the
complex $k$-plane.
The principal branch of the dilogarithm $\operatorname{Li}_2(z)$ has a
branch point at $z=1$, with the principal cut along $[1,\infty)$
\cite{maximon2003, olver2010}. Hence the branch points of
$\widehat P_{\rm st}(k)$ in Eq.~\eqref{st-characteristic-function-LM-external} are determined
by
\begin{eqnarray}
-\frac{D_1 k^2}{\eta}=1,
\end{eqnarray}
which gives
\begin{eqnarray}
k_+=i\beta,\qquad k_-=-i\beta,\qquad
\beta=\sqrt{\frac{\eta}{D_1}} .
\end{eqnarray}
% The preimage of the principal cut $z\in[1,\infty)$ under the mapping
% $z=-D_1k^2/\eta$ consists of two cuts on the imaginary $k$-axis, extending
% from $i\beta$ to $i\infty$ and from $-i\beta$ to $-i\infty$.
Under the mapping
$z=-D_1k^2/\eta$,
the principal branch cut
$z\in[1,\infty)$
is mapped onto two branch cuts
on the imaginary $k$-axis,
extending from $i\beta$ to $i\infty$
and from $-i\beta$ to $-i\infty$.

For $x>0$, since
\begin{eqnarray}
e^{-ikx}=e^{-i(\operatorname{Re}k)x}e^{(\operatorname{Im}k)x},
\end{eqnarray}
the factor $e^{-ikx}$ decays in the lower half-plane. The Fourier contour can
therefore be deformed downward. In doing so, it cannot cross the cut
emanating from $k_-=-i\beta$, but is instead deformed along its two sides;
the corresponding branch-cut contribution is determined by the discontinuity
of $\widehat P_{\rm st}(k)$ across this cut.

\begin{figure}[htbp] 
\centering 
\begin{tikzpicture}[scale=0.65, >=Stealth] 
% ------------------------------------------------- % Axes % ------------------------------------------------- 
\draw[->, thick] (-4,0) -- (4,0) node[right] {$\operatorname{Re} k$}; 
\draw[->, thick] (0,-4.3) -- (0,2.3) node[above] {$\operatorname{Im} k$}; 
% ------------------------------------------------- % Original contour C % ------------------------------------------------- 
\draw[very thick, blue!70!black] (-4,0) -- (4,0); 
\draw[very thick, blue!70!black, ->] (-1.8,0) -- (-1.2,0); \draw[very thick, blue!70!black, ->] (-0.2,0) -- (1.3,0); 
%\node[above] at (1.0,0.18) {$C$}; 
% ------------------------------------------------- % Branch point and geometry % ------------------------------------------------- 
\coordinate (bp) at (0,-1.45); \def\rho{0.4} 
% Endpoints of the small circle 
\path (bp) ++(180:\rho) coordinate (arcL); 
\path (bp) ++(0:\rho) coordinate (arcR); 
% Auxiliary points for placing the arrow on the upper semicircle 
\path (bp) ++(140:\rho) coordinate (arcA); 
\path (bp) ++(40:\rho) coordinate (arcB); 
% ------------------------------------------------- % Highlighted leading-contribution region % ------------------------------------------------- 
\def\gap{0.02} \fill[blue!10, rounded corners=2pt] (-\rho,-1.45) rectangle (-\gap,-2.15); 
\fill[blue!10, rounded corners=2pt] (\gap,-1.45) rectangle (\rho,-2.15); 
% ------------------------------------------------- % Branch point and label % ------------------------------------------------- 
\filldraw[black] (bp) circle (2.2pt); \node[right] at (0.3,-1.45) {$k_-=-i\beta$}; 
% ------------------------------------------------- % Branch cut: blue zigzag line, manually drawn % ------------------------------------------------- 
\draw[red, very thick] (0,-1.45) -- (0.07,-1.65) -- (-0.07,-1.85) -- (0.07,-2.05) -- (-0.07,-2.25) -- (0.07,-2.45) -- (-0.07,-2.65) -- (0.07,-2.85) -- (-0.07,-3.05) -- (0.07,-3.25) -- (-0.07,-3.45) -- (0.07,-3.65) -- (-0.07,-3.85) -- (0,-4.15); 
\node[black, below] at (0,-4.2) {branch cut }; 
% ------------------------------------------------- % Deformed contour around the cut % ------------------------------------------------- % Left side C1' 
\draw[orange!90!black, very thick] (-\rho,-4.05) -- (arcL); \draw[orange!90!black, very thick, ->] (-\rho,-3.45) -- (-\rho,-2.35); 
%\node[orange!90!black, left] at (-0.54,-2.85) {$C_1'$}; 
% Small arc C0' : upper semicircle 
\draw[orange!90!black, very thick] (arcL) arc[start angle=180,end angle=140,radius=\rho]; 
\draw[orange!90!black, very thick, ->] (arcA) arc[start angle=140,end angle=40,radius=\rho]; 
\draw[orange!90!black, very thick] (arcB) arc[start angle=40,end angle=0,radius=\rho]; 
%\node[orange!90!black, above] at (0.2,-1.02) {$C_0'$}; 
% Right side C2' 
\draw[orange!90!black, very thick] (arcR) -- (\rho,-4.05); \draw[orange!90!black, very thick, ->] (\rho,-2.35) -- (\rho,-3.45); 
%\node[orange!90!black, right] at (0.54,-2.85) {$C_2'$}; 
% ------------------------------------------------- % Points on the two sides of the branch cut % ------------------------------------------------- 
\coordinate (kl) at (-\rho,-2.15); 
\coordinate (kr) at (\rho,-2.15); 
\filldraw[black] (kl) circle (2pt); 
\filldraw[black] (kr) circle (2pt); 
\node[left] at (-0.54,-2.15) {$k_L$}; 
\node[right] at (0.54,-2.15) {$k_R$}; 
\draw[dashed, gray] (-\rho,-2.15) -- (\rho,-2.15); 
% -------------------------------------------------
% Leading contribution label
% -------------------------------------------------
\draw[->, thick] (-2.2,-1.05) -- (-0.25,-1.88);
\node[left, align=right] at (-2.2,-1.05)
{leading contribution \\ (small-$r$ region)};
\end{tikzpicture} 
\caption{Contour deformation for the far-tail asymptotics for $x>0$.
The original Fourier contour on the real $k$-axis, shown in blue, is
deformed into the lower half-plane, where $e^{-ikx}$ decays. The nearest
nonanalyticity encountered in this deformation is the branch point
$k_-=-i\beta$, and the red branch cut is chosen to extend downward from it.
The orange contour runs along the two sides of this cut, parametrised by
$k_L(r)=-0^+-i(\beta+r)$ and $k_R(r)=+0^+-i(\beta+r)$. The shaded region
marks the small-$r$ neighbourhood of $k_-$, which gives the leading
contribution because the factor $e^{-rx}$ localises the cut integral to
$r=O(1/x)$ as $x\to\infty$.}
\label{fig:branch-cut-contour}
\end{figure}
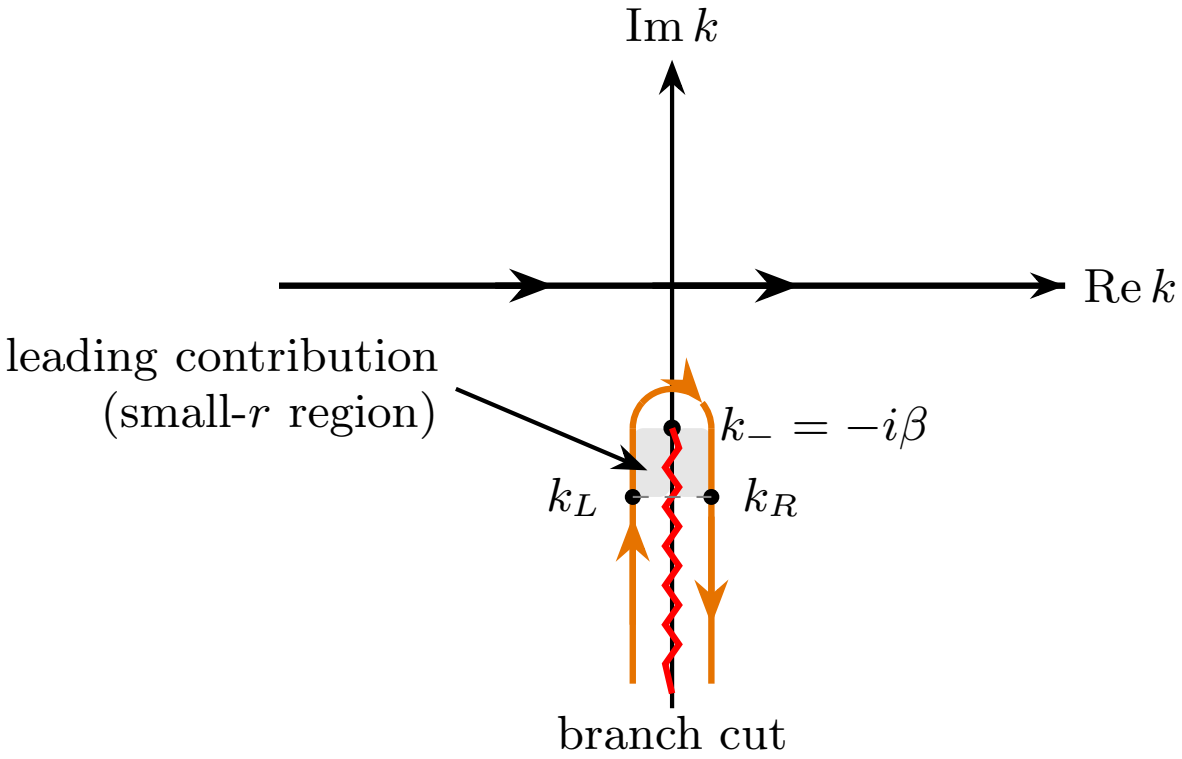 

As shown in Fig.~\ref{fig:branch-cut-contour}, we parametrise the two sides
of the cut by
\begin{eqnarray}
\nonumber
k_L(r)=-0^+-i(\beta+r),\quad
k_R(r)=+0^+-i(\beta+r) ,\\
\end{eqnarray}
where $r>0$ is the distance from the branch point $k_-=-i\beta$ along the
cut. 
% Along both sides,
% \begin{eqnarray}
% e^{-ik_{L,R}(r)x}=e^{-\beta x}e^{-rx}.
% \end{eqnarray}
\textcolor{blue}{ Taking into account the orientations
of the two sides of the cut, the stationary PDF in Eq.~\eqref{eq-external-pdf} can be represented as 
\begin{eqnarray}
\nonumber
P_{\rm st}(x)
&=&
\frac{i e^{-\beta x}}{2\pi}
\int_0^\infty e^{-rx}\left[
\widehat P_{\rm st}(k_L(r))
-
\widehat P_{\rm st}(k_R(r))
\right]dr,\\
\label{cf-local-expansion}
\end{eqnarray}
where 
\begin{eqnarray}
\nonumber
&&\widehat P_{\rm st}(k_L(r))
-
\widehat P_{\rm st}(k_R(r))\\
\nonumber
&&=\exp\left[
\frac{\gamma}{2\lambda}
\operatorname{Li}_2\left(
-\frac{ k_L(r)^2}{\beta^2}
\right)
\right]
-
\exp\left[
\frac{\gamma}{2\lambda}
\operatorname{Li}_2\left(
-\frac{ k_R(r)^2}{\beta^2}
\right)
\right],\\
\end{eqnarray} with $
-{k_{L,R}(r)^2}/{\beta^2}
=
\left(1+{r}/{\beta}\right)^2\mp i0^{+}.
$}

\textcolor{blue}{
To calculate the integral, we use the reflection identity for the dilogarithm~\cite{maximon2003},
\begin{eqnarray}
\label{eq-li2-reflection}
\operatorname{Li}_2(z)
+
\operatorname{Li}_2(1-z)
=
\frac{\pi^2}{6}-\ln z\,\ln(1-z),
\end{eqnarray}
where $\ln(\cdot)$ denotes the principal logarithm \cite{ahlfors1979}, satisfying 
$\ln z=\ln|z|+i\mathrm{arg}(z)$, with
$-\pi<\mathrm{arg}(z)\leq\pi$.
At $z>1$, one has 
$\ln[1-(z\pm i0^{+})]=\ln(z-1)\mp i\pi$, and $\operatorname{Li}_2(1-z)$ is real for $z>1$,  thus 
\begin{eqnarray}
\operatorname{Li}_2(z\pm i0^{+})
&=& \operatorname{Re}\operatorname{Li}_2(z)
\pm i\pi\ln z,
\end{eqnarray}
where \begin{eqnarray}\label{Re}
\operatorname{Re}\operatorname{Li}_2(z)
=
\frac{\pi^2}{6}
-\operatorname{Li}_2(1-z)
-\ln z\,\ln(z-1).
\end{eqnarray}}
\textcolor{blue}{Combining these results and using
$e^{-i\theta}-e^{i\theta}=-2i\sin\theta$, we obtain
\begin{eqnarray}
\label{eq-st-real-integral}
\nonumber
P_{\rm st}(x)&=&\frac{e^{-\beta x}}{\pi}\int_0^\infty e^{-rx}\exp\left[\frac{\gamma}{2\lambda}
\operatorname{Re}\operatorname{Li}_2\left(\left(1+\frac{r}{\beta}\right)^2\right)\right]\\
&&\hspace{10mm}\times\sin\left[\frac{\gamma\pi}{\lambda}\ln\left(1+\frac{r}{\beta}\right)\right]dr.
\end{eqnarray}
}
\textcolor{blue}{
The stationary characteristic function \eqref{st-characteristic-function-LM-external} is even in
$k$, so its inverse Fourier transform satisfies $P_{\rm st}(-x)=P_{\rm st}(x)$. Thus, for $x<0$,
the same integral representation holds.}

\textcolor{blue}{Although the cut extends to infinity, the factor $e^{-rx}$ localises the
cut integral to $r=O(1/x)$ as $x\to\infty$. Hence the leading far-tail
asymptotics only requires the local discontinuity of
$\widehat P_{\rm st}(k)$ near $k_-$. Thus the leading local contribution to
\eqref{eq-external-pdf} is
\begin{eqnarray}
\nonumber
P_{\rm st}(x)
&\sim&
\frac{e^{-\beta x}}{\pi}
\int_0^{r_0} e^{-rx}
\exp\left[
\frac{\gamma}{2\lambda}
\operatorname{Re}\operatorname{Li}_2
\left(\left(1+\frac{r}{\beta}\right)^2\right)
\right]
\\
&&\hspace{10mm}\times
\sin\left[
\frac{\gamma\pi}{\lambda}
\ln\left(1+\frac{r}{\beta}\right)
\right]dr
\label{eq-st-cut-discontinuity}
\end{eqnarray}
where $r_0>0$ is chosen sufficiently small so that the parametrised points
remain in a local neighbourhood of $k_-=-i\beta$ and $r_0/\beta\ll1$.
From Eq.~\eqref{Re}, we obtain 
\begin{eqnarray}\label{Re0}
\operatorname{Re}\operatorname{Li}_2
\left(\left(1+{r}/{\beta}\right)^2\right)
\sim \frac{\pi^2}{6},\quad r\to0,
\end{eqnarray}
and
\begin{eqnarray}\label{sin0}
\sin\left[
\frac{\gamma\pi}{\lambda}
\ln\left(1+{r}/{\beta}\right)
\right]
\sim
\frac{\gamma\pi}{\beta\lambda}r,\quad r\to0.
\end{eqnarray}
Substituting Eqs.~\eqref{Re0} and~\eqref{sin0} into Eq.~\eqref{eq-st-cut-discontinuity} gives the far-tail behaviour of the PDF with $x\to+\infty$}
\begin{eqnarray}\label{pdf-LM-ex_stationary-tail}
\nonumber
P_{\rm st}(x)
&\sim&
C_{\rm st} e^{-\beta x}
\int_0^{r_0} r e^{-rx}dr\\ 
\nonumber
&=&\textcolor{blue}{
C_{\mathrm{st}}\frac{e^{-\beta x}}{x^2}
\left[1-(1+r_0x)e^{-r_0x}\right]}
\\
&\sim&
C_{\rm st}\frac{e^{-\beta x}}{x^2},
\end{eqnarray}with
\begin{eqnarray}
C_{\rm st}
=
\frac{\gamma}{\beta\lambda }
\exp\left(
\frac{\gamma\pi^2}{12\lambda}
\right)
\end{eqnarray}
\textcolor{blue}{Here $r_0$ is chosen small enough to hold the local
expansion in~\eqref{cf-local-expansion}, but is then kept fixed as
$x\to+\infty$, so that $r_0x\to\infty$.}
Eq.~\eqref{pdf-LM-ex_stationary-tail} takes the form of the PDF ~\eqref{st-pdf-LM-external} in the main text when $x>0$.
By symmetry, the same asymptotic form holds for $x<0$, with the contribution
coming from the branch point $k_+=i\beta$.

\section{Fokker-Planck equation interpretation}
\label{app-c}

We finally show that the inequivalence between the internal and
external harmonic potentials can also be understood at the level of the Fokker-Planck equation. 

\subsection{Internal construction}

Since LM is generated by a gamma subordination, the corresponding
forward equations are not local second-order Fokker-Planck equations. Instead,
they involve nonlocal operators.
The gamma subordinator has the Laplace transform
\begin{eqnarray}
\nonumber
\int_0^\infty e^{-s\tau}h(\tau,t)d\tau
=
\left(1+\frac{s}{\eta}\right)^{-\gamma t}
=
\exp\left(-t\Phi(s)\right),\\
\end{eqnarray}
with its Laplace exponent
\begin{eqnarray}
\Phi(s)=\gamma\ln\left(1+\frac{s}{\eta}\right).
\label{app-gamma-exponent}
\end{eqnarray}

For the internal construction, the parent process is the OU
process in operational time. Its forward Fokker-Planck operator is \cite{Risken1984}
\begin{eqnarray}
{\cal L}_{\rm OU}P(x)
=
\lambda\frac{\partial}{\partial x}\left[xP(x)\right]
+
D_1\frac{\partial^2}{\partial x^2}P(x).
\label{app-ou-operator}
\end{eqnarray}
Therefore, the PDF of the composite process satisfies
\begin{eqnarray}
\frac{\partial}{\partial t}P_{\rm int}(x,t)
=
-\Phi(-{\cal L}_{\rm OU})P_{\rm int}(x,t),
\end{eqnarray}
or, using Eq.~\eqref{app-gamma-exponent}, it becomes
\begin{eqnarray}
\frac{\partial}{\partial t}P_{\rm int}(x,t)
=
-\gamma
\ln\left(1-\frac{{\cal L}_{\rm OU}}{\eta}\right)
P_{\rm int}(x,t).
\label{app-internal-fpk}
\end{eqnarray}
Here the operator logarithm in Eq.~\eqref{app-internal-fpk} is defined through the
spectral decomposition of the OU operator. To see this explicitly, let
\begin{eqnarray}
\phi_n(x)
=
e^{-\alpha x^2}
H_n\left(\sqrt{\alpha}x\right),
\qquad n=0,1,2,\ldots ,
\end{eqnarray}
%$\phi_n(x)$ 
be an eigenmode of ${\cal L}_{\rm OU}$, namely \cite{pavliotis2014, Risken1984}
\begin{eqnarray}
	{\cal L}_{\rm OU}\phi_n(x)
	=
	-n\lambda\phi_n(x),
	\qquad n=0,1,2,\ldots .
\end{eqnarray}
Then Eq.~\eqref{app-internal-fpk} acts on this mode as
\begin{eqnarray}
	-\gamma
	\ln\left(1-\frac{{\cal L}_{\rm OU}}{\eta}\right)\phi_n(x)
	=
	-\gamma
	\ln\left(1+\frac{n\lambda}{\eta}\right)\phi_n(x),\nonumber\\
\end{eqnarray}
\textcolor{blue}{which is well defined for every $n\geq0$ since
$1+n\lambda/\eta>0$.}

Using the integral representation of the logarithm, we have \cite{colantoni2023}
\begin{eqnarray}
-\gamma\ln\left(1-\frac{{\cal L}_{\rm OU}}{\eta}\right)
=
\gamma
\int_0^\infty
\left(e^{\tau{\cal L}_{\rm OU}}-1\right)
\frac{e^{-\eta\tau}}{\tau}d\tau,\nonumber\\
\label{app-log-integral}
\end{eqnarray}
where $e^{\tau{\cal L}_{\rm OU}}$ denotes the OU semigroup \cite{uhlenbeckOrnstein1930,Risken1984,phillips1952}. Its action on the
probability density can be written as
\begin{eqnarray}
e^{\tau{\cal L}_{\rm OU}}P_{\rm int}(x,t)
=
\int_{-\infty}^{\infty}
G_{\rm OU}(x,\tau|x')
P_{\rm int}(x',t)dx',\nonumber\\
\label{app-ou-semigroup}
\end{eqnarray}
where $G_{\rm OU}(x,\tau|x')$ is the transition density of the OU parent
process. Substituting Eq.~\eqref{app-ou-semigroup} into Eq.~\eqref{app-log-integral}, the
internal forward equation can be written in the equivalent nonlocal
integro-differential form
\begin{eqnarray}
\frac{\partial}{\partial t}P_{\rm int}(x,t)
&=&
\gamma
\int_0^\infty
\Bigg[
\int_{-\infty}^{\infty}
G_{\rm OU}(x,\tau|x')
P_{\rm int}(x',t)dx'
\nonumber\\
&&
-
P_{\rm int}(x,t)
\Bigg]
\frac{e^{-\eta\tau}}{\tau}d\tau .
\end{eqnarray}
This form explicitly shows the nonlocal nature of the internal construction:
the density at $x$ is coupled to the density at all positions $x'$ through
the OU transition kernel. Thus, the gamma time change acts on the full confined
OU dynamics.

\subsection{External construction}

For the external construction, the process is driven by free LM noise in
physical time,
\begin{eqnarray}
dx(t)=-\lambda x(t)dt+dL(t).
\end{eqnarray}
According to the characteristic exponent of the free LM~\eqref{LM-characteristic-exponent}, the generator of free LM can be obtained as
\begin{eqnarray}
{\cal L}_{\rm LM}
=
-\gamma
\ln\left(1-\frac{D_1}{\eta}\frac{\partial^2}{\partial x^2}\right).
\end{eqnarray}
\textcolor{blue}{which has the well-defined form
$-\gamma\ln(1+D_1k^2/\eta)$ in Fourier
space for all
real $k$.}

Therefore the external forward equation is 
\begin{eqnarray}
\frac{\partial}{\partial t}P_{\rm ext}(x,t)
&=&
\lambda\frac{\partial}{\partial x}\left[xP_{\rm ext}(x,t)\right]
\nonumber\\
&&-
\gamma
\ln\left(1-\frac{D_1}{\eta}\frac{\partial^2}{\partial x^2}\right)
P_{\rm ext}(x,t).\nonumber\\
\label{app-external-fpk}
\end{eqnarray}

This representation
shows that the external construction corresponds to a physical-time harmonic
drift driven by a non-Gaussian noise.

Using the integral representation of the logarithm, the nonlocal LM-noise
operator in Eq.~\eqref{app-external-fpk} can be written as
\begin{eqnarray}
-\gamma\ln\left(
1-\frac{D_1}{\eta}\frac{\partial^2}{\partial x^2}
\right)
=
\gamma\int_0^\infty
\left[
e^{\tau D_1\partial_x^2}-1
\right]
\frac{e^{-\eta\tau}}{\tau}d\tau,\nonumber\\
\end{eqnarray}
where $e^{\tau D_1\partial_x^2}$ is the Brownian semigroup \cite{Risken1984,phillips1952}.  Its kernel is
the Gaussian PDF,
\begin{eqnarray}
G_B(y,\tau)
=
\frac{1}{\sqrt{4\pi D_1\tau}}
\exp\left(
-\frac{y^2}{4D_1\tau}
\right).
\end{eqnarray}
Therefore, the action of the Brownian semigroup on a density can be written as
\begin{eqnarray}
\nonumber
e^{\tau D_1\partial_x^2}P_{\mathrm{ext}}(x,t)
=
\int_{-\infty}^{\infty}
G_B(y,\tau)P_{\mathrm{ext}}(x-y,t)dy .\\
\label{app-brownian-semigroup}
\end{eqnarray}
Substituting Eq.~\eqref{app-brownian-semigroup} into
Eq.~\eqref{app-external-fpk}, the external forward equation becomes
\begin{eqnarray}
\frac{\partial}{\partial t}P_{\rm ext}(x,t)
&=&
\gamma
\int_0^\infty
\Bigg[
\int_{-\infty}^{\infty}
G_B(y,\tau)P_{\rm ext}(x-y,t)dy
\nonumber\\
&&-
P_{\rm ext}(x,t)
\Bigg]
\frac{e^{-\eta\tau}}{\tau}d\tau+\lambda\frac{\partial}{\partial x}
\left[xP_{\rm ext}(x,t)\right].
\nonumber\\
\end{eqnarray}
This form shows that, in the external construction, the harmonic drift acts
locally in physical time, while the LM noise enters through a nonlocal Brownian
semigroup averaged over the gamma operational time.

To conclude, Eqs.~\eqref{app-internal-fpk} and ~\eqref{app-external-fpk}  make the inequivalence between the two constructions
explicit. In the internal case,
gamma subordination acts on the full OU operator,
\begin{eqnarray}\label{generator-internal}
{\cal G}_{\rm int}
=
-\gamma
\ln\left(
1-\frac{1}{\eta}
\left(
\lambda\frac{\partial}{\partial x}(x\,\cdot)
+
D_1\frac{\partial^2}{\partial x^2}
\right)
\right).
\end{eqnarray}
In the external case, the generator is instead the sum of the physical-time
harmonic drift and the LM-noise generator,
\begin{eqnarray}\label{generator-external}
{\cal G}_{\rm ext}
=
\lambda\frac{\partial}{\partial x}(x\,\cdot)
-
\gamma
\ln\left(
1-\frac{D_1}{\eta}
\frac{\partial^2}{\partial x^2}
\right).
\end{eqnarray}

\begingroup
\color{blue}
\section{Convergence of the Hermite expansion for the internal PDF}
\label{app-hermite-convergence}

We justify the interchange of summation and integration in
Eq.~\eqref{internal-pdf-Hermite} leading to
Eq.~\eqref{pdf-LM-internal-final}. Let $I$ be a compact interval
containing $u$ and $u_0$. The Hermite asymptotic expansion (18.15.27),
which is uniform on $I$, together with Stirling's formula (5.11.3)
of Ref.~\cite{olver2010}, gives
\begin{eqnarray}
\sup_{v\in I}\frac{|H_n(v)|}{\sqrt{2^n n!}}
\leq C_I n^{-1/4},\qquad n\geq1,
\label{eq-hermite-compact-bound}
\end{eqnarray}
where $C_I$ is a finite constant depending only on $I$. Since $r=e^{-\lambda\tau}<1$ for each $\tau>0$, the Hermite series
in Eq.~\eqref{G_internal} converges absolutely at each fixed $\tau>0$.

For $u\neq u_0$, the Christoffel-Darboux identity (18.2.12) and
Table~18.3.1 of Ref.~\cite{olver2010} give
\begin{eqnarray}
S_N
&=&\sum_{n=0}^{N}\frac{H_n(u)H_n(u_0)}{2^n n!}
\nonumber\\
&=&\frac{H_{N+1}(u)H_N(u_0)-H_N(u)H_{N+1}(u_0)}
         {2^{N+1}N!(u-u_0)}.
\end{eqnarray}
Using Eq.~\eqref{eq-hermite-compact-bound}, we obtain
\begin{eqnarray}
|S_N|\leq
\frac{\sqrt{2}\,C_I^2}{|u-u_0|}
\left(1+\frac{1}{N}\right)^{1/4} \leq
\frac{2^{3/4}C_I^2}{|u-u_0|},~ N\geq1.\nonumber\\
\end{eqnarray}
Since $S_0=1$, we have $|S_N|\leq M(u,u_0)$ for all $N\geq0$,
where
\begin{eqnarray}
M(u,u_0)
=
\max\left\{
1,{2^{3/4}C_I^2}/{|u-u_0|}
\right\}
<\infty.
\end{eqnarray}
With $S_{-1}=0$, using~(2.10.9) of Ref.~\cite{olver2010}, we obtain
\begin{eqnarray}
&&\sum_{n=0}^{N}\frac{r^n H_n(u)H_n(u_0)}{2^n n!}
=
% \sum_{n=0}^{N}r^n(S_n-S_{n-1})
% \nonumber\\
% && =
r^NS_N+(1-r)\sum_{n=0}^{N-1}r^nS_n.\nonumber\\
\end{eqnarray}
The coefficients on the right are nonnegative. Using $(1-r)\sum_{n=0}^{N-1}r^n=1-r^N$, we obtain 
\begin{eqnarray}
\left|h(\tau,t)\sum_{n=0}^{N}
\frac{r^n H_n(u)H_n(u_0)}{2^n n!}\right|
\leq M(u,u_0)h(\tau,t).
\label{eq-hermite-weighted-partial-bound}
\end{eqnarray}
The right-hand side has integral $M(u,u_0)$ for every $t>0$.

Lebesgue's dominated convergence theorem in Ref.~\cite{rudin1987} gives
\begin{eqnarray}
&&\int_0^\infty h(\tau,t)
\sum_{n=0}^{\infty}\frac{r^n H_n(u)H_n(u_0)}{2^n n!}\,d\tau
\nonumber\\
&=&
\lim_{N\to\infty}\int_0^\infty h(\tau,t)
\sum_{n=0}^{N}\frac{r^n H_n(u)H_n(u_0)}{2^n n!}\,d\tau.
\end{eqnarray}
Integrating each term of the finite sum, using 
$
\int_0^\infty r^n h(\tau,t)\,d\tau
=\left(1+{n\lambda}/{\eta}\right)^{-\gamma t},
$ with $r=e^{-\lambda\tau}$, 
and taking $N\to\infty$, we get
Eq.~\eqref{pdf-LM-internal-final} for $x\neq x_0$. 

At $x=x_0$, the Hermite products become $(H_n(u_0))^2$, so the partial
sums in Eq.~\eqref{internal-pdf-Hermite} are
nonnegative and increase with $N$.
The monotone convergence theorem~\cite{rudin1987} therefore gives the
same interchange, allowing  $N\to\infty$. As $\tau\to0$,
Eqs.~\eqref{pdf-gamma} and~\eqref{pdf-OU} give
\begin{eqnarray}
h(\tau,t)G(x_0,\tau\mid x_0)
\sim\frac{\eta^{\gamma t}}
{\Gamma(\gamma t)\sqrt{4\pi D_1}}\,\tau^{\gamma t-3/2}.
\end{eqnarray}
Thus, at $x=x_0$, the series
converges for $\gamma t>1/2$ and diverges  for
$0<\gamma t\leq1/2$. 

\endgroup

\end{document}